\documentclass[aps,pra,reprint,amsmath,amssymb,superscriptaddress,longbibliography,floatfix]{revtex4-2}

\usepackage[T1]{fontenc}
\usepackage[utf8]{inputenc}
\usepackage{lmodern}
\usepackage{bm}
\usepackage{mathtools}
\usepackage{mathrsfs}

\usepackage{booktabs}
\usepackage{graphicx}
\usepackage{float}
\usepackage{array}
\usepackage{xcolor}

\newif\ifcomments
\commentstrue

\ifcomments

\else

\fi

\definecolor{reviewred}{RGB}{190,0,0}

\usepackage{hyperref}
\usepackage{braket}

\newcommand{\Diss}{\mathcal{D}}
\newcommand{\VN}{\mathrm{VN}}
\allowdisplaybreaks

\newcommand{\Tr}{\operatorname{Tr}}
\newcommand{\FB}{F_{\mathrm B}}
\newcommand{\Fs}{F_{\mathrm s}}
\newcommand{\QSL}{\mathrm{QSL}}
\newcommand{\op}{\mathrm{op}}
\newcommand{\HS}{\mathrm{HS}}
\newcommand{\trn}{\mathrm{tr}}

\newcommand{\norm}[2]{\left\lVert #1\right\rVert_{#2}}
\newcommand{\abs}[1]{\left\lvert #1\right\rvert}
\newcommand{\supp}{\operatorname{supp}}
\newcommand{\rank}{\operatorname{rank}}
\newcommand{\dd}{\mathrm d}
\newcommand{\id}{\mathbb I}

\newtheorem{theorem}{Theorem}
\newtheorem{corollary}{Corollary}

\begin{document}

\title{Quantum speed limits based on Bures fidelity for arbitrary mixed initial states}

\author{Nicolás M. Isa}
\affiliation{Instituto de F\'{i}sica Enrique Gaviola (IFEG-UNC-CONICET), Universidad Nacional de Córdoba, 
Av. Medina Allende s/n , Ciudad Universitaria. (CP:X5000HUA) Córdoba. Argentina}
\author{Ana P. Majtey}
\affiliation{Instituto de F\'{i}sica Enrique Gaviola (IFEG-UNC-CONICET), Universidad Nacional de Córdoba, 
Av. Medina Allende s/n , Ciudad Universitaria. (CP:X5000HUA) Córdoba. Argentina}
\affiliation{Universidad Nacional de Córdoba. Facultad de Matemática, Astronomía, Física y Computación. Grupo de teoría de la materia condensada. Av. Medina Allende s/n , Ciudad Universitaria. (CP:X5000HUA) Córdoba. Argentina}
\author{Tristán M. Osán}
\email{tristan.osan@unc.edu.ar}
\affiliation{Instituto de F\'{i}sica Enrique Gaviola (IFEG-UNC-CONICET), Universidad Nacional de Córdoba, 
Av. Medina Allende s/n , Ciudad Universitaria. (CP:X5000HUA) Córdoba. Argentina}
\affiliation{Universidad Nacional de Córdoba. Facultad de Matemática, Astronomía, Física y Computación. Grupo de teoría de la materia condensada. Av. Medina Allende s/n , Ciudad Universitaria. (CP:X5000HUA) Córdoba. Argentina}

\date{\today}

\begin{abstract}
Quantum speed limits (QSLs) based on the Bures (Uhlmann-Jozsa) fidelity provide a natural framework for open-system dynamics, since this fidelity is well defined for arbitrary density operators. However, fidelity-rate derivations are more manageable for pure initial states, whereas for mixed states the time derivative involves the nontrivial evolution of a matrix square root. Here, we derive the exact time derivative of the Bures fidelity for an arbitrary mixed initial state along its physical trajectory. This yields a positive semidefinite, state-dependent fidelity-sensitivity operator, which reduces to the initial-state projector in the pure-state limit and provides a trajectory-resolved reference before applying operator inequalities.
Using von Neumann's trace inequality, we obtain a singular-value-resolved von Neumann spectral parent QSL, from which operator-, Hilbert-Schmidt-, and trace-norm bounds follow through Schatten-norm relaxations. We analyze the distinct sources of looseness in these bounds: fidelity backtracking, spectral coarse graining, and norm compression. For qubits, the von Neumann spectral parent coincides with the operator-norm branch, and the three Bures Schatten bounds are totally ordered. In higher dimensions, the Schatten branches are only partially ordered, while the von Neumann spectral parent can be strictly stronger than all three, as illustrated by a qutrit cascade. We compare the qubit results with published superfidelity bounds: the operator-norm QSLs coincide exactly, whereas the Bures Hilbert-Schmidt and trace-norm branches can yield tighter bounds. Damped Jaynes-Cummings dynamics illustrates these comparisons and the dependence of the bounds on initial mixedness and reservoir coupling. Finally, a noncommuting dephasing trajectory further illustrates the generality of the qubit Bures relations.
\end{abstract}

\maketitle


\section{Introduction}
\label{sec:introduction}

Quantum speed limits (QSLs) express fundamental restrictions on how rapidly a quantum state can evolve. Originally formulated for isolated systems through the Mandelstam--Tamm and Margolus--Levitin bounds, they have subsequently been extended to nonorthogonal target states, open-system dynamics, and mixed-state preparations 
\cite{Mandelstam1945,Fleming1973,Bhatta1983,Anandan1990,Vaidman1991,Uffink1993,Pfeifer1993,Margolus1998,Brody2003,Giovannetti2003,Luo2004,Levitin2009,Jones2010,Zwierz2012,DeffnerLutz2013,delCampo2013,Taddei2013,Morley-Short2014,Pires2016,Frey2016,Mirkin2016,DeffnerCampbell2017,Campaioli2018,Funo2019,OConnor2021,Lan2022,Hornedal2022,HornedalSonnerborn2023,Bagchi2023,Mai2023,Thakuria2024}.
These extensions are particularly relevant to quantum information processing, where decoherence and imperfect state preparation make the description in terms of density operators unavoidable. A natural way to formulate such limits is to relate the distinguishability of the initial and final states to the rate at which the system evolves.

An important distinguishability measure is the Bures fidelity (also known as Uhlmann--Jozsa fidelity)~\cite{Bures1969,Uhlmann1976,Jozsa1994},
\begin{equation}
 \FB(\rho,\sigma) =\left[\Tr\sqrt{\sqrt\rho\,\sigma\sqrt\rho}\right]^2.
 \label{eq:buresdefintro}
\end{equation}
It is defined for arbitrary density operators and possesses several important properties from a physical perspective. In particular, it is invariant under unitary transformations, nondecreasing under completely positive trace-preserving maps, and admits an operational interpretation in terms of the maximal squared overlap between purifications of the corresponding states. Moreover, it reduces to the squared overlap between state vectors when both density operators represent pure states~\cite{Jozsa1994,NielsenChuang2000,Bengtsson2017}. Importantly, the Bures fidelity provides a natural way to quantify the distinguishability between the initial and evolved states of a quantum system, thereby allowing the construction of QSL bounds in terms of its evolution. In particular, the associated Bures angle has been frequently employed in geometric approaches to QSLs~\cite{DeffnerLutz2013,WuYu2020}, while the time dependence of the fidelity itself provides a direct route to characterizing the dynamical evolution and deriving bounds on the minimum evolution time.

Fidelity-rate approaches bound the variation of this scalar quantity along a trajectory; they are conceptually distinct from information-geometric approaches based directly on quantum Fisher information or other contractive metrics \cite{DeffnerLutz2013,Taddei2013,Pires2016}.

The unified fidelity-based framework introduced in Ref.~\cite{Osan2026} makes clear that, within the assumptions of that construction, an admissible monotone reparametrization of a fixed fidelity does not change the resulting QSL.

For a pure initial state, the Bures fidelity reduces to the expectation value of the evolved density operator in the initial state. Its time derivative is therefore linear in the dynamical generator and can be estimated using familiar inequalities for operators~\cite{Bhatia1997,Simon2005}. The same simplification does not hold for an initially mixed state: although Eq.~\eqref{eq:buresdefintro} remains well defined, its time derivative involves the matrix square root and cannot be obtained by simply replacing the initial projector in the pure-state expression. Thus, the restriction to pure initial states in the direct Bures-fidelity rate construction is a technical feature of the derivation, not a restriction inherent to the Bures fidelity itself.

QSLs valid for mixed initial states have already been developed using relative purity, alternative fidelity
measures, and information-geometric methods~\cite{delCampo2013,Zhang2014,Sun2015,Ektesabi2017,
Osan2026,Taddei2013,Pires2016,WuYu2020,WuYu2018,Campaioli2019}. Recent developments have also addressed the attainability
and tightness of QSLs for general open-system dynamics
\cite{MaiLiuYu2025,MaiYu2025,Srivastav2025}. Among the alternative fidelity measures, superfidelity
provides a tractable upper bound on the Bures fidelity and has been used to construct mixed-state QSLs~\cite{Miszczak2009,Mendo2008,WuYu2020,Osan2026}.
Such approaches are valuable, but replacing the fidelity measure also changes the distinguishability criterion in general dimension. Since mixed preparations naturally arise from thermal states, incomplete control, or reduction of a larger system, it is of interest to formulate fidelity-rate QSLs directly in terms of the exact Bures fidelity of the actual initial state.

Therefore, the purpose of this work is to extend the Bures-fidelity rate construction presented in~\cite{DeffnerLutz2013} to arbitrary mixed initial states, retaining its original mathematical structure, and to examine the relationships among the resulting bounds.

The dimensional dependence of these relations motivates a separate study of qubits and higher-dimensional systems. For qubits, where Bures fidelity and superfidelity coincide~\cite{Miszczak2009,Mendo2008}, the previously published superfidelity bounds also provide a natural benchmark for the damped Jaynes--Cummings dynamics analyzed in Refs.~\cite{DeffnerLutz2013,WuYu2020,Osan2026}. In higher dimensions, our examples illustrate the ordering relations among the bounds obtained from the direct Bures-fidelity construction.

This paper is organized as follows. Section~\ref{sec:framework} recalls the fidelity-rate QSL framework, and Sec.~\ref{sec:buresmixed} develops the mixed-state Bures construction and its bounds. Section~\ref{subsec:qutritmodel} examines their higher-dimensional behavior using a qutrit cascade. Sections~\ref{sec:super} and \ref{sec:qubits} introduce the published superfidelity benchmarks and discuss the qubit case. The damped Jaynes--Cummings model and its numerical analysis are presented in Secs.~\ref{sec:JC} and \ref{sec:numerics}, followed by a noncommuting dephasing example in Sec.~\ref{subsec:noncommutingQubit}. Section~\ref{sec:conclusions} concludes the paper.

\section{Fidelity-rate based bounds to QSLs}
\label{sec:framework}

 Let $\rho_t$ be a differentiable density-operator trajectory on $0\le t\le\tau$ and let $F(t)=F(\rho_0,\rho_t)$ be an absolutely continuous fidelity-like quantity satisfying
\begin{equation}
 0\le F(t)\le 1,
 \qquad
 F(0)=1.
 \nonumber
\end{equation}
The framework of Ref.~\cite{Osan2026} introduces a monotone differentiable function $D$ and the composition
\begin{equation}
 \mathcal L_D(t)=D(F(t)).
 \nonumber
\end{equation}
Because $D^{-1}[D(F(t))]=F(t)$, the differential step underlying the final QSL reduces to
\begin{equation}
 -\dot F(t)\le \abs{\dot F(t)}.
 \nonumber 
\end{equation}
Let $b(t)\geq 0$ be an integrable instantaneous upper
bound on the magnitude of the fidelity rate, i.e.,
\begin{equation}
 \abs{\dot F(t)}\le b(t),
 \nonumber 
\end{equation}
then
\begin{align}
 1-F(\tau)
 &= -\int_0^\tau \dot F(t)\,\dd t  \nonumber\\
 &\le \int_0^\tau \abs{\dot F(t)}\,\dd t  \nonumber\\
 &\le \int_0^\tau b(t)\,\dd t.
 \nonumber
\end{align}
Defining
\begin{equation}
 B(\tau)=\frac{1}{\tau}\int_0^\tau b(t)\,\dd t,
 \nonumber 
\end{equation}
whenever $B(\tau)$ is nonzero we obtain,
\begin{equation}
 {
 \tau\ge \tau_{\QSL}^{(b)}
 \doteq\frac{1-F(\tau)}{B(\tau)} .}
 \label{eq:generic_qsl}
\end{equation}
Therefore, once the fidelity has been fixed, the essential task is to construct useful upper bounds on $|\dot F|$~\cite{DeffnerLutz2013,Osan2026}.

Before introducing any upper bound, the exact time derivative itself defines a trajectory-resolved fidelity-variation benchmark,
\begin{equation}
 \tau_F\doteq
 \frac{1-F(\tau)}{\tau^{-1}\int_0^\tau |\dot F(t)|\,\dd t}.
 \label{eq:tauF}
\end{equation}
Whenever the denominator is nonzero,
\begin{equation}
\tau\ge\tau_F\ge\tau_{\QSL}^{(b)}.
 \nonumber 
\end{equation}
The quantity $\tau_F$ should be read as an exact, trajectory-dependent benchmark rather than as a generator-only estimate: it retains the full fidelity history.  It becomes equal to the actual duration whenever $F(t)$ decreases monotonically, and any loss before a dynamical upper bound is introduced is therefore purely a path-backtracking effect~\cite{DeffnerLutz2013,Breuer2009, Laine2010, Xu2010, Hou2011, Osan2026}.

Throughout the paper we assume a time-local equation of motion
\begin{equation}
 \dot\rho_t= L_t(\rho_t),
 \label{eq:master}
\end{equation}
with $\rho_t$ remaining a density operator.  Since $\rho_t$ is Hermitian with unit trace,
\begin{equation}
 \dot\rho_t=\dot\rho_t^\dagger,
 \qquad
 \Tr\dot\rho_t=0.
 \nonumber 
\end{equation}
For an operator $A$ with singular values $s_1\ge s_2\ge\cdots\ge0$, we use
\begin{equation}
 \norm{A}{\op}=s_1,
 \quad
 \norm{A}{\HS}=\left(\sum_i s_i^2\right)^{1/2},
 \quad
 \norm{A}{\trn}=\sum_i s_i,
 \nonumber 
\end{equation}
and the Schatten-norm hierarchy~\cite{Watrous2018}
\begin{equation}
 \norm{A}{\op}\le\norm{A}{\HS}\le\norm{A}{\trn}.
 \nonumber 
\end{equation}

\section{Bures-fidelity QSLs for an arbitrary mixed initial state}
\label{sec:buresmixed}

\subsection{Bures-fidelity time rate}

We start from the Bures fidelity given by~\cite{Bures1969,Uhlmann1976,Jozsa1994},
\begin{equation}
 \FB(\rho_0,\rho_t)
 =\left[
 \Tr\sqrt{\sqrt{\rho_0}\rho_t\sqrt{\rho_0}}
 \right]^2,
 \nonumber 
\end{equation}
and introduce
\begin{equation}
 X_t\doteq\sqrt{\rho_0}\rho_t\sqrt{\rho_0},
 \qquad
 g_t\doteq\Tr\sqrt{X_t},
 \nonumber 
\end{equation}
so that
\begin{equation}
 \FB(t)=g_t^2.
 \nonumber 
\end{equation}
We first state the regularity convention used throughout.  On intervals where $X_t>0$, all expressions below are ordinary Fr\'echet derivatives.  If $X_t$ is rank deficient but has locally constant rank, $X_t^{-1/2}$ denotes the inverse square root on $\supp X_t$ (equivalently, the Moore--Penrose inverse of $\sqrt{X_t}$), and the derivative formula remains valid.  More generally, it is sufficient that $F_{\mathrm B}(t)$ be absolutely continuous, that the derivative formula hold almost everywhere, and that the resulting majorants be integrable.  Isolated rank-changing times can then be treated by splitting the interval and taking limits.  Appendix~\ref{app:rank} gives the precise interpretation.
\begin{theorem}[Bures-fidelity time rate]
\label{thm:BuresDerivative}
 Under the regularity assumptions stated above, the Bures-fidelity time rate obeys the following identity almost everywhere:
\begin{align}
 \dot F_{\mathrm B}(t)&=\Tr[\Omega_t\dot\rho_t], \nonumber\\
 \Omega_t&=g_t\sqrt{\rho_0}X_t^{-1/2}\sqrt{\rho_0}\ge0.
 \nonumber 
\end{align}
For full-rank $X_t$ this is an ordinary Fr\'echet derivative; on locally constant-rank sectors the inverse square root is restricted to $\supp X_t$.
\end{theorem}
\noindent\emph{Proof.} For a positive definite matrix $X_t$, the derivative of the trace spectral function is
\begin{equation}
 \frac{\dd}{\dd t}\Tr\sqrt{X_t}
 =\frac12\Tr\left(X_t^{-1/2}\dot X_t\right).
 \nonumber 
\end{equation}
Since
\begin{equation}
 \dot X_t=\sqrt{\rho_0}\dot\rho_t\sqrt{\rho_0},
 \nonumber
\end{equation}
we obtain
\begin{align}
 \dot g_t
 &=\frac12\Tr\left[
 X_t^{-1/2}\sqrt{\rho_0}\dot\rho_t\sqrt{\rho_0}
 \right]  \nonumber\\
 &=\frac12\Tr\left[
 \sqrt{\rho_0}X_t^{-1/2}\sqrt{\rho_0}\dot\rho_t
 \right].
 \nonumber 
\end{align}
Using $\dot\FB=2g_t\dot g_t$ and cyclicity of the trace gives the exact identity
\begin{equation}
 {
 \dot\FB(t)=\Tr\left[\Omega_t\dot\rho_t\right],}
 \label{eq:FdotOmega}
\end{equation}
where we define the positive operator
\begin{equation}
 {
 \Omega_t
 =g_t\sqrt{\rho_0}X_t^{-1/2}\sqrt{\rho_0}.}
 \label{eq:OmegaDef}
\end{equation}
\hfill$\square$

\bigskip
Here and below, $X_t^{-1/2}$ is understood on the support of $X_t$ whenever a support-restricted inverse is required.  On full-rank sectors, Eq.~\eqref{eq:OmegaDef} represents the Fr\'echet derivative of $F_{\mathrm B}$ with respect to $\rho_t$ under the trace pairing, $\dd F_{\mathrm B}=\Tr(\Omega_t\,\dd\rho_t)$ \cite{Bhatia1997}. On locally constant-rank sectors, it is interpreted as the corresponding derivative along admissible tangent directions, using the support inverse square root.  We will therefore call $\Omega_t$ the \emph{Bures-fidelity sensitivity operator}.  This terminology should not be confused with a Riemannian gradient defined using the Bures metric itself.

Several immediate properties will be useful.  First,
\begin{equation}
 \Omega_t\ge0.
 \nonumber 
\end{equation}
Second, using cyclicity of the trace and the definition of $X_t$,
\begin{align}
 \Tr(\Omega_t\rho_t)
 &=g_t\Tr\left(X_t^{-1/2}X_t\right)  \nonumber\\
 &=g_t\Tr\sqrt{X_t}
 =g_t^2
 =\FB(t),
 \nonumber 
\end{align}
where the second equality is understood on the support of $X_t$.  Most importantly, for the dynamics \eqref{eq:master},
\begin{equation}
 \abs{\dot\FB(t)}
 =\abs{\Tr[\Omega_t L_t(\rho_t)]}.
 \label{eq:FdotL}
\end{equation}
Equation~\eqref{eq:FdotL} is the mixed-state analogue of the pure-state expression $|\Tr[\rho_0 L_t(\rho_t)]|$ used in the Bures derivation of Refs.~\cite{DeffnerLutz2013,Osan2026}.

\subsection{Direct von Neumann bound}
\label{subsec:Bvn}

Let $\omega_i(t)$ be the singular values of $\Omega_t$ and $\lambda_i(t)$ those of $L_t(\rho_t)$, both arranged in nonincreasing order.  Since $\Omega_t\ge0$, the $\omega_i(t)$ are its eigenvalues.  For an orthonormal eigenbasis $\{|\omega_i(t)\rangle\}_{i=1}^{d}$, the spectral decomposition is
\begin{equation*}
 \Omega_t=\sum_{i=1}^{d}\omega_i(t)|\omega_i(t)\rangle\langle\omega_i(t)|.
\end{equation*}
The eigenbasis can be chosen arbitrarily within degenerate eigenspaces.  Von Neumann's trace inequality
\cite{vonNeumann1937,Mirsky1975,Grigorieff1991}
gives
\begin{equation}
 {
 \abs{\dot\FB(t)}
 =\abs{\Tr[\Omega_t L_t(\rho_t)]}
 \le \sum_i\omega_i(t)\lambda_i(t).}
 \label{eq:VN}
\end{equation}
It is important to emphasize that Eq.~\eqref{eq:VN} is already sufficient to construct a QSL. No replacement of the singular values by a single extremal norm is required.  Define the \emph{direct von Neumann spectral rate bound}
\begin{equation}
 b_{\mathrm B}^{(\mathrm{VN})}(t)
 \doteq\sum_i\omega_i(t)\lambda_i(t),
 \label{eq:BuresVNSpeed}
\end{equation}
and its time average
\begin{equation}
 B_{\mathrm B}^{(\mathrm{VN})}(\tau)
 \doteq\frac1\tau\int_0^\tau
 \sum_i\omega_i(t)\lambda_i(t)\,\dd t.
 \nonumber 
\end{equation}
The generic integration step then yields
\begin{equation}
 {
 \tau_{\QSL}^{\mathrm B,(\mathrm{VN})}
 =\frac{1-\FB(\tau)}{B_{\mathrm B}^{(\mathrm{VN})}(\tau)}.}
 \label{eq:BuresQvn}
\end{equation}

In what follows, we refer to Eq.~\eqref{eq:BuresQvn}
as the \emph{direct von Neumann bound} or as the
\emph{singular-value-resolved spectral parent QSL}.

\subsection{Operator norm bound}
\label{subsec:Bop}

Starting from Eq.~\eqref{eq:VN} and using $\lambda_i\le\lambda_1=\norm{L_t(\rho_t)}{\op}$,
\begin{align}
 \sum_i\omega_i\lambda_i
 &\le \lambda_1\sum_i\omega_i \nonumber\\
 &=\norm{\Omega_t}{\trn}\norm{L_t(\rho_t)}{\op}.
 \label{eq:VNleOp}
\end{align}
Hence
\begin{equation}
 {
 \abs{\dot\FB(t)}
 \le
 \norm{\Omega_t}{\trn}\norm{L_t(\rho_t)}{\op}.}
 \nonumber 
\end{equation}
Define
\begin{equation}
 B_{\mathrm B}^{(\op)}(\tau)
 =\frac1\tau\int_0^\tau
 \norm{\Omega_t}{\trn}\norm{L_t(\rho_t)}{\op}\,\dd t.
 \nonumber 
\end{equation}
Equation~\eqref{eq:generic_qsl} yields
\begin{equation}
 {
 \tau_{\QSL}^{\mathrm B,(\op)}
 =\frac{1-\FB(\tau)}{B_{\mathrm B}^{(\op)}(\tau)}.}
 \label{eq:BuresQop}
\end{equation}

\subsection{Trace norm bound}

Starting again from Eq.~\eqref{eq:VN}, but now using
$\omega_i\le\omega_1=\norm{\Omega_t}{\op}$, we obtain
\begin{align}
 \sum_i\omega_i\lambda_i
 &\le \omega_1\sum_i\lambda_i \nonumber\\
 &=\norm{\Omega_t}{\op}\norm{L_t(\rho_t)}{\trn}.
 \label{eq:VNleTr}
\end{align}
Therefore,
\begin{equation}
 {
 \abs{\dot\FB(t)}
 \le
 \norm{\Omega_t}{\op}\norm{L_t(\rho_t)}{\trn}.}
 \nonumber 
\end{equation}
Define
\begin{equation}
 B_{\mathrm B}^{(\trn)}(\tau)
 =\frac1\tau\int_0^\tau
 \norm{\Omega_t}{\op}\norm{L_t(\rho_t)}{\trn}\,\dd t,
 \nonumber 
\end{equation}
which gives
\begin{equation}
 {
 \tau_{\QSL}^{\mathrm B,(\trn)}
 =\frac{1-\FB(\tau)}{B_{\mathrm B}^{(\trn)}(\tau)}.}
 \label{eq:BuresQtr}
\end{equation}

\subsection{Hilbert-Schmidt bound}

At the singular-value level, Cauchy--Schwarz gives
\begin{align}
 \sum_i\omega_i\lambda_i
 &\le
 \left(\sum_i\omega_i^2\right)^{1/2}
 \left(\sum_i\lambda_i^2\right)^{1/2}\nonumber\\
 &=\norm{\Omega_t}{\HS}\norm{L_t(\rho_t)}{\HS}.
 \label{eq:VNtoHS}
\end{align}
Equivalently, the Hilbert--Schmidt Cauchy--Schwarz inequality applied directly to Eq.~\eqref{eq:FdotL} gives
\begin{equation}
 \abs{\dot\FB(t)}
 \le
 \norm{\Omega_t}{\HS}\norm{L_t(\rho_t)}{\HS}.
 \nonumber 
\end{equation}
Thus,
\begin{equation}
 B_{\mathrm B}^{(\HS)}(\tau)
 =\frac1\tau\int_0^\tau
 \norm{\Omega_t}{\HS}\norm{L_t(\rho_t)}{\HS}\,\dd t,
 \nonumber 
\end{equation}
and
\begin{equation}
 {
 \tau_{\QSL}^{\mathrm B,(\HS)}
 =\frac{1-\FB(\tau)}{B_{\mathrm B}^{(\HS)}(\tau)}.}
 \label{eq:BuresQhs}
\end{equation}

\subsection{Spectral parent bound and Schatten-relaxed hierarchy}
\label{subsec:BuresHierarchy}

From Eq.~\eqref{eq:VN} one obtains three compact descendants:
\begin{align}
 b_{\mathrm B}^{(\op)}(t)
 &=\norm{\Omega_t}{\trn}\norm{\dot\rho_t}{\op},
 \label{eq:BuresOpSpeed}\\
 b_{\mathrm B}^{(\HS)}(t)
 &=\norm{\Omega_t}{\HS}\norm{\dot\rho_t}{\HS},
 \label{eq:BuresHSSpeed}\\
 b_{\mathrm B}^{(\trn)}(t)
 &=\norm{\Omega_t}{\op}\norm{\dot\rho_t}{\trn}.
 \label{eq:BuresTrSpeed}
\end{align}

The inequalities follow from the three Schatten estimates derived above.

With
\begin{equation}
 B_{\mathrm B}^{(q)}(\tau)
 =\frac1\tau\int_0^\tau b_{\mathrm B}^{(q)}(t)\,\dd t,
 \qquad
 q\in\{\op,\HS,\trn\},
 \nonumber
\end{equation}
we define
\begin{equation}
 \tau_{\QSL}^{\mathrm B,(q)}
 =\frac{1-\FB(\tau)}{B_{\mathrm B}^{(q)}(\tau)}.
 \label{eq:BuresQq}
\end{equation}
The common numerator makes the hierarchy immediate, but it is useful to state the pointwise and integrated steps together.

\begin{theorem}[Spectral-parent hierarchy]
\label{thm:SpectralParent}
At every regular time,
\begin{equation}
 {
 |\dot\FB(t)|
 \le b_{\mathrm B}^{(\mathrm{VN})}(t)
 \le
 \min_{q\in\{\op,\HS,\trn\}}
 b_{\mathrm B}^{(q)}(t).}
 \label{eq:VNPointwiseHierarchy}
\end{equation}
If $1-\FB(\tau)>0$ and the four averages are finite, then
\begin{equation}
 {
 \tau_{\QSL}^{\mathrm B,(\mathrm{VN})}
 \ge
 \max\left\{
 \tau_{\QSL}^{\mathrm B,(\op)},
 \tau_{\QSL}^{\mathrm B,(\HS)},
 \tau_{\QSL}^{\mathrm B,(\trn)}
 \right\}.}
 \label{eq:VNdominance}
\end{equation}
\end{theorem}

\noindent\emph{Proof.} The first inequality in Eq.~\eqref{eq:VNPointwiseHierarchy} is Eq.~\eqref{eq:VN}.  The remaining three follow respectively from Eqs.~\eqref{eq:VNleOp}, \eqref{eq:VNtoHS}, and \eqref{eq:VNleTr}.  Hence, for each $q\in\{\op,\HS,\trn\}$,
\begin{equation}
 B_{\mathrm B}^{(\mathrm{VN})}(\tau)
 \le B_{\mathrm B}^{(q)}(\tau).
 \label{eq:VNAverageHierarchy}
\end{equation}
Because the QSLs have the same positive numerator $1-\FB(\tau)$, taking reciprocals of the positive denominators in Eq.~\eqref{eq:VNAverageHierarchy} gives Eq.~\eqref{eq:VNdominance}.\hfill$\square$

Under the same nontrivial-endpoint and finiteness assumptions, the exact fidelity-variation benchmark in Eq.~\eqref{eq:tauF} gives the physically useful integrated chain
\begin{equation}
 {
 \tau\ge\tau_F^{\mathrm B}
 \ge\tau_{\QSL}^{\mathrm B,(\mathrm{VN})}
 \ge\max_q\tau_{\QSL}^{\mathrm B,(q)}.}
 \nonumber 
\end{equation}

The first step contains no operator relaxation at all: it uses the exact fidelity evolution. The role of von Neumann's trace inequality is to replace the exact directional response with a spectral quantity that can be bounded independently of the relative orientation of the operators.

The three descendants retain different compressed aspects of the two singular-value profiles, so they are not universally ordered with respect to one another.  Their pairwise order depends on how the two singular-value profiles enter the different norm products.  

The three descendants obey a useful constraint that is stronger than the absence of a total order.
\begin{corollary}[Schatten interpolation]
\label{cor:geometricConstraint}
At every regular time,
\begin{equation}
\left[b_{\mathrm B}^{(\HS)}(t)\right]^2
\le
b_{\mathrm B}^{(\op)}(t)b_{\mathrm B}^{(\trn)}(t),
\label{eq:geometricPointwise}
\end{equation}
and, provided the QSL denominators are finite and positive and the endpoint displacement is nonzero,
\begin{equation}
 {
 \tau_{\QSL}^{\mathrm B,(\HS)}
 \ge
 \sqrt{\tau_{\QSL}^{\mathrm B,(\op)}
       \tau_{\QSL}^{\mathrm B,(\trn)}}.}
 \label{eq:geometricQSL}
\end{equation}
In particular,
\begin{equation}
 \tau_{\QSL}^{\mathrm B,(\HS)}
 \ge \min\left\{\tau_{\QSL}^{\mathrm B,(\op)},
 \tau_{\QSL}^{\mathrm B,(\trn)}\right\},
 \nonumber 
\end{equation}
so the Hilbert--Schmidt branch cannot be strictly the weakest of the three descendants.
\end{corollary}
\noindent\emph{Proof.}
The Schatten interpolation inequality
\begin{equation}
 \norm{A}{\HS}^{2}\le\norm{A}{\op}\norm{A}{\trn}
 \nonumber
\end{equation}
applied separately to $A=\Omega_t$ and $A=\dot\rho_t$ proves Eq.~\eqref{eq:geometricPointwise}. Cauchy--Schwarz for the time integrals then yields
\begin{align}
 B_{\mathrm B}^{(\HS)}(\tau)
 &\le \frac1\tau\int_0^\tau
 \sqrt{b_{\mathrm B}^{(\op)}(t)b_{\mathrm B}^{(\trn)}(t)}\,\dd t\nonumber\\
 &\le \sqrt{B_{\mathrm B}^{(\op)}(\tau)B_{\mathrm B}^{(\trn)}(\tau)}.
 \nonumber
\end{align}
All three QSLs have the same positive numerator, so taking reciprocals proves Eq.~\eqref{eq:geometricQSL}; the final conclusion follows from the elementary geometric-mean inequality. \hfill$\square$

The descendants can therefore cross, but their order is constrained. Strict improvement of the VN parent over all three descendants can occur simultaneously in $d>2$, as illustrated below by the qutrit cascade (Sec.~\ref{subsec:qutritmodel}).

The extension of these interpolation relations to arbitrary
conjugate Schatten exponents is developed in
Appendix~\ref{app:schatten-general}.

\subsection{Spectral information in higher dimensions}
\label{subsec:higherD}

The distinction between the spectral rate bound in Eq.~\eqref{eq:BuresVNSpeed} and its operator-norm descendant in Eq.~\eqref{eq:BuresOpSpeed} can become nontrivial when the tangent singular values are not all equal.  A simple local full-rank diagnostic is already sufficient.  At $t=0$ for a full-rank initial state, Eq.~\eqref{eq:OmegaDef} gives
\begin{equation}
 \Omega_0=\id_d.
 \nonumber 
\end{equation}
For a traceless Hermitian tangent $\dot{\rho}_0$ with singular values $(1,1,0,\ldots)$,
\begin{equation}
 b_{\mathrm B}^{(\mathrm{VN})}=b_{\mathrm B}^{(\trn)}=2,
 \qquad
 b_{\mathrm B}^{(\HS)}=\sqrt{2d},
 \qquad
 b_{\mathrm B}^{(\op)}=d.
 \label{eq:counterOrder}
\end{equation}
For comparison, in the pure-reference branch the three norms of $\Omega_t$ equal unity, so Eqs.~\eqref{eq:BuresOpSpeed}--\eqref{eq:BuresTrSpeed} reduce to the standard norm ordering $b_{\mathrm B}^{(\op)}\le b_{\mathrm B}^{(\HS)}\le b_{\mathrm B}^{(\trn)}$.  For $d>2$, Eq.~\eqref{eq:counterOrder} instead gives $b_{\mathrm B}^{(\mathrm{VN})}=b_{\mathrm B}^{(\trn)}<b_{\mathrm B}^{(\HS)}<b_{\mathrm B}^{(\op)}$.  Thus, the instantaneous descendant order can reverse, while this particular diagnostic also shows that the spectral parent need not be strictly separated from every descendant.   Section~\ref{subsec:qutritmodel} illustrates strict spectral improvement over all three descendants after time integration.

\subsection{Recovery of the pure-initial-state Bures bounds}
\label{subsec:purereduction}

Suppose
\begin{equation}
 \rho_0=|\psi_0\rangle\langle\psi_0|.
 \nonumber
\end{equation}
Then
\begin{equation}
 X_t=\rho_0\rho_t\rho_0=\FB(t)\rho_0,
 \nonumber
\end{equation}
and on the one-dimensional support of $\rho_0$,
\begin{equation}
 X_t^{-1/2}=\FB(t)^{-1/2}\rho_0,
 \qquad
 g_t=\sqrt{\FB(t)}.
 \nonumber
\end{equation}
For $\FB(t)>0$,
\begin{equation}
 {\Omega_t=\rho_0.}
 \nonumber 
\end{equation}
 At isolated zeros of $\FB$, the projector is recovered as the continuous extension from $\FB>0$.  Hence
\begin{equation}
 \norm{\Omega_t}{\op}
 =\norm{\Omega_t}{\HS}
 =\norm{\Omega_t}{\trn}
 =1,
 \nonumber
\end{equation}
and Eqs.~\eqref{eq:BuresQop}, \eqref{eq:BuresQhs}, and \eqref{eq:BuresQtr} reduce exactly to the open-system Bures QSLs derived in Refs.~\cite{DeffnerLutz2013,Osan2026} for a pure initial state.

This reduction is a central consistency requirement: the present construction changes only the treatment of an arbitrary mixed $\rho_0$, not the pure-state limit of the published theory.

\subsection{Exact fidelity variation and endpoint backtracking}

 To quantify the backtracking loss in the benchmark $\tau_F$ of Eq.~\eqref{eq:tauF}, introduce the total downward and upward fidelity variations,
\begin{equation}
 V_-\doteq\int_{\dot F<0}(-\dot F)\,\dd t,
 \qquad
 V_+\doteq\int_{\dot F>0}\dot F\,\dd t.
 \nonumber
\end{equation}
Then
\begin{equation}
 1-F(\tau)=V_--V_+,
 \qquad
 \int_0^\tau|\dot F|\,\dd t=V_-+V_+,
 \nonumber
\end{equation}
and therefore,
\begin{equation}
 {
 \frac{\tau_F}{\tau}
 =\frac{V_--V_+}{V_-+V_+}
 =1-\frac{2V_+}{V_-+V_+}.}
 \label{eq:backtrackingRatio}
\end{equation}
For a nontrivial trajectory with $V_-+V_+>0$, Eq.~\eqref{eq:backtrackingRatio} shows that $\tau_F=\tau$ if and only if $V_+=0$, i.e., if and only if $F(t)$ is nonincreasing almost everywhere.  Any fidelity revival contributes a positive $V_+$ and necessarily lowers $\tau_F$.

\subsection{Equality conditions and sources of loss}
\label{app:equality}

The hierarchy
\begin{equation}
 |\dot F_{\mathrm B}|
 \le b_{\mathrm B}^{(\mathrm{VN})}
 \le b_{\mathrm B}^{(q)}
 \nonumber
\end{equation}
contains several logically distinct relaxations.  This section records the equality conditions needed to identify where tightness is lost in this chain.  Unless stated otherwise, the discussion refers to a regular time and to a nonzero tangent $A_t\doteq\dot\rho_t$.  The stationary case $A_t=0$ trivially saturates all instantaneous inequalities.

\subsubsection{Exact fidelity rate to the von Neumann parent}

Because $\Omega_t\ge0$ and $A_t$ is Hermitian, write the Jordan decomposition
\begin{equation}
 A_t=A_{t,+}-A_{t,-},
 \qquad
 |A_t|=A_{t,+}+A_{t,-},
 \nonumber 
\end{equation}
with $A_{t,+}A_{t,-}=0$.  Then
\begin{align}
 |\Tr(\Omega_tA_t)|
 &\le \Tr(\Omega_t|A_t|)
 \label{eq:SignCancellationBound}\\
 &\le \sum_i\omega_i\lambda_i.
 \nonumber 
\end{align}
For the first inequality, set
\begin{equation}
 x_+\doteq\Tr(\Omega_tA_{t,+}),
 \qquad
 x_-\doteq\Tr(\Omega_tA_{t,-}).
 \nonumber
\end{equation}
Both are nonnegative, and Eq.~\eqref{eq:SignCancellationBound} is simply
$|x_+-x_-|\le x_++x_-$.  Hence, equality holds if and only if
$x_+x_-=0$.  For positive-semidefinite factors,
$\Tr(\Omega_tA_{t,\pm})=0$ is equivalent to
$\supp A_{t,\pm}\subseteq\ker\Omega_t$.  Therefore,
\begin{equation}
 {
 \begin{gathered}
 |\Tr(\Omega_tA_t)|=\Tr(\Omega_t|A_t|)\\
 \iff\quad \supp A_{t,+}\subseteq\ker\Omega_t\\
 \text{or}\quad \supp A_{t,-}\subseteq\ker\Omega_t
 \end{gathered}}
 \label{eq:SignSectorEquality}
\end{equation}
The possibility that one sign sector vanishes is included in this statement.

The second inequality is the eigenvalue rearrangement inequality for the two positive operators $\Omega_t$ and $|A_t|$.  Equality holds if and only if there exists an orthonormal basis in which both operators are diagonal and their eigenvalues can be paired in the same nonincreasing order,
\begin{equation}
 \Omega_t=\sum_i\omega_i|e_i\rangle\langle e_i|,
 \qquad
 |A_t|=\sum_i\lambda_i|e_i\rangle\langle e_i|,
 \label{eq:CoorderedBasis}
\end{equation}
with the usual freedom to rotate inside degenerate eigenspaces.  Thus, equality in the original von Neumann bound requires \emph{both} Eq.~\eqref{eq:SignSectorEquality} and the co-ordered spectral-subspace condition \eqref{eq:CoorderedBasis}.  The former concerns cancellation between the positive and negative parts of the physical tangent; the latter concerns the placement of the absolute tangent spectrum relative to the sensitivity spectrum.

A useful consequence follows immediately.  If both $\rho_0$ and $\rho_t$ are full rank, then $X_t>0$ and $\Omega_t>0$. Every nonzero traceless Hermitian tangent has both $A_{t,+}\ne0$ and $A_{t,-}\ne0$, so $x_+>0$ and $x_->0$.  Consequently,
\begin{equation}
 {
 |\dot F_{\mathrm B}(t)|
 < b_{\mathrm B}^{(\mathrm{VN})}(t)}
 \nonumber 
\end{equation}
whenever both $\rho_0$ and $\rho_t$ are full rank and $\dot\rho_t\neq 0$. Therefore, saturation of the canonical VN estimate requires either a vanishing tangent or a nontrivial kernel of $\Omega_t$ capable of hiding one sign sector. This condition is independent of the subsequent Schatten relaxations.

\subsubsection{Von Neumann parent to the Schatten descendants}

The three later relaxations depend only on the ordered nonnegative vectors
$\bm\omega=(\omega_1,\ldots,\omega_d)$ and
$\bm\lambda=(\lambda_1,\ldots,\lambda_d)$. Therefore, their equality conditions are scalar and can be stated without reference to singular vectors.

For the operator-generator descendant,
\begin{align}
 b_{\mathrm B}^{(\op)}-b_{\mathrm B}^{(\mathrm{VN})}
 &=\lambda_1\sum_i\omega_i-\sum_i\omega_i\lambda_i\nonumber\\
 &=\sum_i\omega_i(\lambda_1-\lambda_i)\ge0.
 \nonumber 
\end{align}
Every summand is nonnegative.  If $r_{\Omega}=\rank\Omega_t$, then $\omega_i>0$ exactly for $i\le r_{\Omega}$, and hence,
\begin{equation}
 {
 b_{\mathrm B}^{(\mathrm{VN})}=b_{\mathrm B}^{(\op)}
 \iff
 \lambda_1=\lambda_2=\cdots=\lambda_{r_{\Omega}}.}
 \label{eq:OpEqualityAppendix}
\end{equation}
No condition is imposed on $\lambda_i$ for $i>r_{\Omega}$ because those components carry zero $\omega_i$ weight.  In particular, if $\Omega_t$ is full rank, equality requires the complete tangent singular spectrum to be flat.

For the Hilbert--Schmidt descendant, Eq.~\eqref{eq:VNtoHS} is the Cauchy--Schwarz inequality in $\mathbb R^d$.  For nonzero $\bm\omega$ and $\bm\lambda$, equality is equivalent to linear dependence of the two nonnegative vectors.  Thus,
\begin{equation}
 {
 \begin{aligned}
 b_{\mathrm B}^{(\mathrm{VN})}=b_{\mathrm B}^{(\HS)}
 \quad\iff\quad
 \lambda_i&=c\,\omega_i\quad\text{for all }i,\\[-1mm]
 &\hspace{9mm}\text{for some }c>0
 \end{aligned}}
 \label{eq:HSEqualityAppendix}
\end{equation}
In the nontrivial case this condition automatically implies equal spectral supports, $\rank|A_t|=\rank\Omega_t$.

For the trace-generator descendant,
\begin{align}
 b_{\mathrm B}^{(\trn)}-b_{\mathrm B}^{(\mathrm{VN})}
 &=\omega_1\sum_i\lambda_i-\sum_i\omega_i\lambda_i\nonumber\\
 &=\sum_i\lambda_i(\omega_1-\omega_i)\ge0.
 \nonumber 
\end{align}
Let
\begin{equation}
 m_{\Omega}\doteq\dim\ker(\omega_1\id-\Omega_t)
 \nonumber
\end{equation}
be the multiplicity of the largest eigenvalue of $\Omega_t$.  Because the nonzero $\lambda_i$ occupy the first $\rank A_t$ positions in decreasing order,
\begin{equation}
 {
 b_{\mathrm B}^{(\mathrm{VN})}=b_{\mathrm B}^{(\trn)}
 \iff
 \rank A_t\le m_{\Omega}.}
 \label{eq:TrEqualityAppendix}
\end{equation}
Equivalently, every index carrying nonzero tangent singular weight must lie in the maximal-$\omega$ plateau.

Equations~\eqref{eq:OpEqualityAppendix}, \eqref{eq:HSEqualityAppendix}, and \eqref{eq:TrEqualityAppendix} are necessary and sufficient and include degeneracies explicitly.  They also clarify the qubit case.  A nonzero traceless qubit tangent has $\lambda_1=\lambda_2=v_t$, so Eq.~\eqref{eq:OpEqualityAppendix} is always satisfied and $b_{\mathrm B}^{(\mathrm{VN})}=b_{\mathrm B}^{(\op)}$.  By contrast, the Hilbert--Schmidt and trace-generator descendants coincide with the VN parent only when $\omega_+=\omega_-$.  At that spectrally isotropic point all three Schatten descendants coalesce with the VN parent even though the exact fidelity rate vanishes, illustrating again that branch coalescence and exact tightness are different notions.

\subsubsection{Integrated equality and QSL saturation}

The pointwise criteria above pass to the time-integrated bounds without ambiguity because all gaps are nonnegative.  Define
\begin{align}
 \Delta_{\mathrm{VN}}(t)
 &\doteq b_{\mathrm B}^{(\mathrm{VN})}(t)-|\dot F_{\mathrm B}(t)|\ge0,
 \nonumber\\
 \Delta_q(t)
 &\doteq b_{\mathrm B}^{(q)}(t)-b_{\mathrm B}^{(\mathrm{VN})}(t)\ge0.
 \nonumber 
\end{align}
Write $A_F=\int_0^\tau|\dot F_{\mathrm B}(t)|\,\dd t$, $A_{\mathrm{VN}}=\tau B_{\mathrm B}^{(\mathrm{VN})}(\tau)$ and $A_q=\tau B_{\mathrm B}^{(q)}(\tau)$.
Whenever these functions are integrable,
\begin{align}
 A_{\mathrm{VN}}-A_F
 &=\int_0^\tau\Delta_{\mathrm{VN}}(t)\,\dd t, \nonumber\\
 A_q-A_{\mathrm{VN}}
 &=\int_0^\tau\Delta_q(t)\,\dd t.
 \nonumber
\end{align}
Hence,
\begin{equation}
 A_F=A_{\mathrm{VN}}
 \iff \Delta_{\mathrm{VN}}(t)=0\ \text{almost everywhere},
 \nonumber 
\end{equation}
and
\begin{equation}
 A_{\mathrm{VN}}=A_q
 \iff \Delta_q(t)=0\ \text{almost everywhere}.
 \nonumber 
\end{equation}
For a nontrivial endpoint, the common numerator then implies
\begin{equation}
 {
 \begin{aligned}
 \tau_{\QSL}^{\mathrm B,(\mathrm{VN})}
 &=\tau_{\QSL}^{\mathrm B,(q)}\\
 &\iff
 b_{\mathrm B}^{(\mathrm{VN})}(t)
 =b_{\mathrm B}^{(q)}(t)
 \quad\text{a.e.}
 \end{aligned}}
 \nonumber 
\end{equation}

Finally, the complete chain from the actual duration to a Schatten QSL is
\begin{equation}
 1-F_{\mathrm B}(\tau)
 \le A_F\le A_{\mathrm{VN}}\le A_q.
 \nonumber 
\end{equation}

For $1-F_{\mathrm B}(\tau)>0$, equality
$\tau_{\QSL}^{\mathrm B,(q)}=\tau$ holds if and only if all three independent requirements are satisfied almost everywhere on $[0,\tau]$:
\begin{enumerate}
 \item $\dot F_{\mathrm B}(t)\le0$, so there is no endpoint backtracking;
 \item $\Delta_{\mathrm{VN}}(t)=0$, so both equality conditions in Eqs.~\eqref{eq:SignSectorEquality} and \eqref{eq:CoorderedBasis} hold;
 \item $\Delta_q(t)=0$, so the appropriate condition among Eqs.~\eqref{eq:OpEqualityAppendix}, \eqref{eq:HSEqualityAppendix}, or \eqref{eq:TrEqualityAppendix} holds.
\end{enumerate}
For the VN parent itself the third condition is absent.  This gives a necessary-and-sufficient classification of the losses in the chain
\begin{equation}
 \begin{gathered}
 \text{endpoint displacement}
 \longrightarrow
 \text{exact variation}\\
 \longrightarrow
 \text{VN parent}
 \longrightarrow
 \text{Schatten descendant}.
 \end{gathered}
 \nonumber
\end{equation}

\subsection{Hamiltonian dynamics as a special case}

For unitary evolution,
\begin{equation}
 \dot\rho_t=\frac{1}{i\hbar}[H_t,\rho_t].
 \nonumber
\end{equation}
The general bounds above remain valid after substituting this generator.  If one follows the von Neumann/Schatten route (the ``ML-type'' route in the terminology of Ref.~\cite{Osan2026}) more literally and first uses the triangle inequality on the commutator, Eq.~\eqref{eq:FdotOmega} gives
\begin{align}
 \abs{\dot\FB(t)}
 &\le\frac1\hbar
 \left(
 \abs{\Tr(\Omega_tH_t\rho_t)}
 +\abs{\Tr(\Omega_t\rho_tH_t)}
 \right).
 \nonumber 
\end{align}
Since $H_t$ is Hermitian, $H_t\rho_t$ and $\rho_tH_t$ have the same singular values.  Therefore the same von Neumann estimates yield
\begin{align}
 \abs{\dot\FB(t)}
 &\le \frac{2}{\hbar}
 \norm{\Omega_t}{\trn}
 \norm{H_t\rho_t}{\op},
 \nonumber\\ 
 \abs{\dot\FB(t)}
 &\le \frac{2}{\hbar}
 \norm{\Omega_t}{\op}
 \norm{H_t\rho_t}{\trn}.
 \nonumber 
\end{align}


\section{Qutrit cascade: finite-time spectral improvement}
\label{subsec:qutritmodel}

A three-level cascade provides a minimal, analytically tractable example in which the tangent singular values need not be degenerate and the spectral bound can improve on all three Schatten branches.

We consider a three-level cascade
\[
    \ket{2}\longrightarrow\ket{1}\longrightarrow\ket{0},
\]
generated by
\begin{equation}
    \dot{\rho}_t
    =
    \kappa_1 \Diss[\ket{0}\!\bra{1}]\,\rho_t
    +
    \kappa_2 \Diss[\ket{1}\!\bra{2}]\,\rho_t ,
\label{eq:qutritGenerator}
\end{equation}
where $\kappa_1,\kappa_2>0$ and
\begin{equation}
    \Diss[J]\rho
    =
    J\rho J^\dagger
    -\frac{1}{2}\{J^\dagger J,\rho\}.
 \nonumber
\end{equation}
We take an initially diagonal full-rank state
\begin{equation}
    \rho_0
    =
    \operatorname{diag}
    \bigl(
        p_0^{(0)},
        p_1^{(0)},
        p_2^{(0)}
    \bigr),
    \qquad
    p_j^{(0)}>0,
    \qquad
    \sum_{j=0}^{2}p_j^{(0)}=1,
\label{eq:qutrit-initial-general}
\end{equation}
with the upper level initially sufficiently populated so that
\begin{equation}
    \kappa_2 p_2^{(0)}
    >
    \kappa_1 p_1^{(0)} .
\label{eq:feeding-condition}
\end{equation}
Since the dissipative dynamics in
Eq.~\eqref{eq:qutritGenerator} does not generate coherences from a
state that is diagonal in the cascade basis, the trajectory remains
diagonal,
\begin{equation}
    \rho_t
    =
    \operatorname{diag}
    \bigl(
        p_0(t),
        p_1(t),
        p_2(t)
    \bigr).
 \nonumber
\end{equation}
The populations obey
\begin{equation}
    \dot p_2=-\kappa_2p_2,
    \qquad
    \dot p_1=\kappa_2p_2-\kappa_1p_1,
    \qquad
    \dot p_0=\kappa_1p_1 .
\label{eq:qutrit-rate-equations}
\end{equation}
For $\kappa_1\neq\kappa_2$ their solution is
\begin{align}
    p_2(t)
    &=
    p_2^{(0)}e^{-\kappa_2t},
     \nonumber\\
    p_1(t)
    &=
    p_1^{(0)}e^{-\kappa_1t}
    +
    \frac{\kappa_2p_2^{(0)}}{\kappa_1-\kappa_2}
    \left(
        e^{-\kappa_2t}
        -
        e^{-\kappa_1t}
    \right),
     \nonumber\\
    p_0(t)
    &=
    1-p_1(t)-p_2(t).
\nonumber 
\end{align}

The population flow already displays the spectral feature of
interest. The upper-level population decreases monotonically,
$\dot p_2<0$, whereas the ground-state population increases
monotonically, $\dot p_0>0$. Under
condition~\eqref{eq:feeding-condition},
\begin{equation}
    \dot p_1(0)
    =
    \kappa_2p_2^{(0)}
    -
    \kappa_1p_1^{(0)}
    >0,
 \nonumber
\end{equation}
so the intermediate level is initially populated faster than it
decays. Since $p_1(t)\to0$ as $t\to\infty$, it reaches a maximum at a
finite time $t^{\star}$ determined by
\begin{equation}
    \dot p_1(t^{\star})=0,
 \nonumber
\end{equation}
or equivalently
\begin{equation}
    \kappa_2p_2(t^{\star})
    =
    \kappa_1p_1(t^{\star}).
\label{eq:tmax-condition}
\end{equation}
At this instant the incoming population current
$\kappa_2p_2$ from $\ket{2}$ exactly balances the outgoing current
$\kappa_1p_1$ towards $\ket{0}$.

Because $\rho_0$ and $\rho_t$ commute, the Bures quantities entering
the QSL take a particularly simple form. Defining
\begin{equation}
    g_t
    =
    \sum_{j=0}^{2}
    \sqrt{
        p_j^{(0)}p_j(t)
    },
\nonumber 
\end{equation}
the Bures fidelity is
\begin{equation}
    F_B(t)=g_t^2,
 \nonumber
\end{equation}
and the Bures sensitivity operator is diagonal in the same basis,
with eigenvalues
\begin{equation}
    \omega_j(t)
    =
    g_t
    \sqrt{
        \frac{p_j^{(0)}}{p_j(t)}
    }.
\label{eq:qutrit-omega}
\end{equation}
Since $\Omega_t\ge0$, these eigenvalues are also its singular values.

For the full-rank initial state in
Eq.~\eqref{eq:qutrit-initial-general}, all three populations remain
strictly positive at every finite time. Consequently,
\begin{equation}
    X_t
    =
    \sqrt{\rho_0}\,
    \rho_t\,
    \sqrt{\rho_0}
    =
    \operatorname{diag}
    \left(
        p_0^{(0)}p_0(t),
        p_1^{(0)}p_1(t),
        p_2^{(0)}p_2(t)
    \right)
 \nonumber
\end{equation}
remains full rank for all finite $t$. Hence,
\begin{equation}
    \operatorname{rank}X_t
    =
    \operatorname{rank}\rho_0
    =
    3,
 \nonumber
\end{equation}
and the regular expression for the sensitivity operator is valid
throughout any finite-time interval considered below.

On the other hand,
Eq.~\eqref{eq:qutrit-rate-equations} gives
\begin{equation}
    \dot{\rho}_t
    =
    \operatorname{diag}
    \left(
        \kappa_1p_1,\,
        \kappa_2p_2-\kappa_1p_1,\,
        -\kappa_2p_2
    \right).
\nonumber 
\end{equation}
Since $\dot{\rho}_t$ is Hermitian and diagonal, its singular values
are the decreasing rearrangement of
\begin{equation}
    \left\{
        \kappa_1p_1(t),\,
        \left|
            \kappa_2p_2(t)
            -
            \kappa_1p_1(t)
        \right|,\,
        \kappa_2p_2(t)
    \right\}.
\label{eq:qutrit-singular-values}
\end{equation}
Unlike in the qubit case, these three singular values are not
kinematically constrained to be degenerate and may change their
relative ordering during the evolution. In particular,
Eq.~\eqref{eq:tmax-condition} implies
\begin{equation}
    \left|
        \kappa_2p_2(t^{\star})
        -
        \kappa_1p_1(t^{\star})
    \right|
    =0.
 \nonumber
\end{equation}
Thus, at $t=t^{\star}$,
\begin{equation}
    \dot{\rho}_{t^{\star}}
    =
    \operatorname{diag}(a,0,-a),
    \qquad
    a\doteq
    \kappa_1p_1(t^{\star})
    =
    \kappa_2p_2(t^{\star}),
 \nonumber
\end{equation}
and therefore,
\begin{equation}
    s^\downarrow
    \bigl(
        \dot{\rho}_{t^{\star}}
    \bigr)
    =
    (a,a,0).
 \nonumber
\end{equation}
Therefore, the cascade generates a genuinely time-dependent and
anisotropic tangent spectrum without requiring coherent driving or a
more complicated open-system dynamics.

Thus, the two singular-value profiles entering the direct VN estimate are
available analytically. If
$\omega_i^\downarrow(t)$ and
$\lambda_i^\downarrow(t)$ denote, respectively, the singular values
of $\Omega_t$ and $\dot{\rho}_t$, independently ordered in decreasing
order at each time, the direct spectral rate bound is
\begin{equation}
    b_B^{(\VN)}(t)
    =
    \sum_{i=1}^{3}
    \omega_i^\downarrow(t)
    \lambda_i^\downarrow(t).
\nonumber 
\end{equation}

The Schatten-norm rate bounds are those of Eqs.~\eqref{eq:BuresOpSpeed}--\eqref{eq:BuresTrSpeed}, and the hierarchy of Theorem~\ref{thm:SpectralParent} applies directly.

To illustrate the resulting finite-time behavior, we now choose
\begin{equation}
    \rho_0
    =
    \operatorname{diag}(0.05,0.05,0.90),
    \qquad
    \kappa_1=1,
    \qquad
    \kappa_2=0.8 .
\label{eq:qutritParams}
\end{equation}
For these parameters,
\begin{align}
    p_2(t)
    &=
    0.90e^{-0.8t},
     \nonumber\\
    p_1(t)
    &=
    3.6e^{-0.8t}
    -
    3.55e^{-t},
     \nonumber\\
    p_0(t)
    &=
    1
    -
    4.5e^{-0.8t}
    +
    3.55e^{-t},
 \nonumber
\end{align}
and the maximum of the intermediate-level population occurs at
\begin{equation}
    t^{\star}
    =
    5\ln
    \left(
        \frac{3.55}{2.88}
    \right)
    \simeq
    1.04579.
\nonumber 
\end{equation}
Therefore, all four Bures fidelity-rate bounds can be evaluated directly from
Eqs.~\eqref{eq:qutrit-omega} and
\eqref{eq:qutrit-singular-values}, without numerical matrix
diagonalization. The only spectral operation required for the direct
VN branch is the independent decreasing rearrangement of the
singular values of $\Omega_t$ and $\dot{\rho}_t$ at each time.

The QSLs are then evaluated using Eqs.~\eqref{eq:BuresQvn} and \eqref{eq:BuresQq}.

\begin{figure}[t]
 \centering
 \includegraphics[width=\columnwidth]{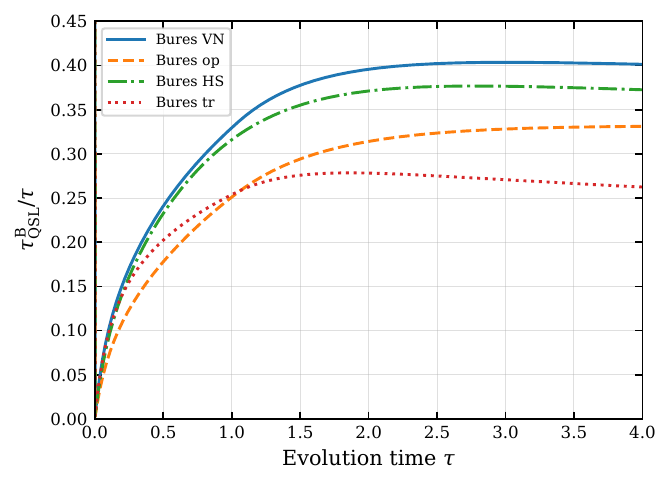}
 \caption{Four normalized Bures-fidelity quantum speed limits,
 $\tau_{\mathrm{QSL}}/\tau$, for the qutrit cascade defined by
 Eqs.~\eqref{eq:qutritGenerator} and \eqref{eq:qutritParams}.
 The direct von Neumann spectral bound dominates its operator-,
 Hilbert--Schmidt-, and trace-norm Schatten descendants, whose
 relative ordering can change with the evolution time.
 Only Bures-fidelity bounds are shown.}
 \label{fig:qutritCascadeVN}
\end{figure}

Figure~\ref{fig:qutritCascadeVN} displays only the four normalized
Bures QSLs $\tau_{\mathrm{QSL}}/\tau$. The values quoted below at
$\tau=2$ are unnormalized QSL times. The direct VN spectral branch
remains strictly above all three
Schatten descendants over the displayed finite-time interval. Thus,
the additional singular-value information retained by the parent
bound produces a genuine finite-time improvement and not merely an
instantaneous one. The crossings among the operator-,
Hilbert--Schmidt-, and trace-norm descendants separately illustrate
that these three norm-relaxed branches have no universal mutual
ordering in dimensions larger than two.

At $\tau=2$,
\begin{align}
    \tau_{\QSL}^{\mathrm B,(\VN)}
    &=
    0.79152,
    &
    \tau_{\QSL}^{\mathrm B,(\HS)}
    &=
    0.74237,
    \nonumber\\
    \tau_{\QSL}^{\mathrm B,(\op)}
    &=
    0.62823,
    &
    \tau_{\QSL}^{\mathrm B,(\trn)}
    &=
    0.55652.
\nonumber 
\end{align}
Hence,
\begin{equation}
    \tau_{\QSL}^{\mathrm B,(\VN)}
    >
    \tau_{\QSL}^{\mathrm B,(\HS)}
    >
    \tau_{\QSL}^{\mathrm B,(\op)}
    >
    \tau_{\QSL}^{\mathrm B,(\trn)}
    \qquad
    (\tau=2).
 \nonumber
\end{equation}


\paragraph*{Exact fidelity-variation benchmark.}

For the commuting cascade, the exact rate is
$\dot\FB=\sum_{j=0}^{2}\omega_j\dot p_j$, where $\omega_j$ are the
level-indexed eigenvalues in Eq.~\eqref{eq:qutrit-omega}, not necessarily
ordered. Introducing the population currents
$\mathcal J_{10}=\kappa_1p_1$ and $\mathcal J_{21}=\kappa_2p_2$ gives
\begin{equation}
 \dot\FB=\mathcal J_{10}(\omega_0-\omega_1)
 +\mathcal J_{21}(\omega_1-\omega_2).
 \nonumber 
\end{equation}
For the parameters in Eq.~\eqref{eq:qutritParams}, when
$0<t\leq t^\star$, both $p_0$ and $p_1$ exceed their initial values,
while $p_2$ decreases. Thus $\omega_0,\omega_1<g_t<\omega_2$ and
$\mathcal J_{21}\geq\mathcal J_{10}>0$. Hence
$\dot\FB<\mathcal J_{21}(g_t-\omega_2)<0$.
For $t>t^\star$, the intermediate population decreases, giving
$\dot\FB<\mathcal J_{10}\omega_0-\mathcal J_{21}\omega_2$.
The explicit population solutions and $p_0(t)\geq0.05$ imply
\begin{align}
 &\frac{\mathcal J_{10}\omega_0}{\mathcal J_{21}\omega_2}
 =\sqrt{\frac{0.05}{p_0(t)}}\left(5u^2-\frac{355}{72}u^3\right)\nonumber\\
 &\hspace{1em}\leq 5u^2-\frac{355}{72}u^3
 \leq\frac{3840}{5041}<1,\quad u=e^{-0.2t}.
 \nonumber 
\end{align}
Here the cubic is nonnegative on $[0,1]$ and attains its maximum
at $u=48/71$. Thus $\dot\FB<0$ for all $t>0$, despite the nonmonotonic
intermediate population. Consequently, the exact variation benchmark
satisfies
\begin{equation}
 \frac{\tau_{F_{\mathrm B}}}{\tau}
 =\frac{1-\FB(\tau)}{\int_0^\tau |\dot\FB(t)|\,\dd t}=1,\qquad \tau>0.
 \nonumber 
\end{equation}
There is therefore no fidelity backtracking in this example.
Since both $\rho_0$ and $\rho_t$ are full rank at finite times and the tangent is
nonzero, the loss of tightness of the VN bound in
Fig.~\ref{fig:qutritCascadeVN} is entirely due to the trace inequality;
any further loss arises from the Schatten relaxations
(Sec.~\ref{app:equality}).

\section{Superfidelity QSL bounds for qubits}
\label{sec:super}

For the qubit comparison in the damped Jaynes--Cummings model,
we use only the operator-, Hilbert--Schmidt-, and trace-norm
superfidelity QSLs previously derived in Refs.~\cite{WuYu2020,Osan2026}.
No new superfidelity spectral QSL is introduced here. In particular,
the qutrit analysis is restricted to Bures fidelity.  The superfidelity is~\cite{Miszczak2009, Mendo2008}
\begin{equation}
 \Fs(\rho_0,\rho_t)
 =\Tr(\rho_0\rho_t)
 +\sqrt{1-\Tr\rho_0^2}\sqrt{1-\Tr\rho_t^2}.
 \nonumber 
\end{equation}
Introduce the purities $P_0=\Tr\rho_0^2$ and $P_t=\Tr\rho_t^2$,
and define the nonnegative weight
\begin{equation}
 a_t=\sqrt{\frac{1-P_0}{1-P_t}},
 \qquad w_t=1+a_t,
 \nonumber 
\end{equation}
where the expressions are taken on regular intervals, with the
appropriate limiting prescription at exceptional points.
For $q\in\{\op,\HS,\trn\}$, the corresponding QSL is
\begin{equation}
 \tau_{\QSL}^{\mathrm s,(q)}
 =\frac{1-\Fs(\tau)}{B_{\mathrm s}^{(q)}(\tau)},
 \nonumber 
\end{equation}
where
\begin{align}
 B_{\mathrm s}^{(\op)}(\tau)
 &=\frac1\tau\int_0^\tau
 w_t\norm{\dot\rho_t}{\op}\,\dd t,
 \nonumber\\ 
 B_{\mathrm s}^{(\HS)}(\tau)
 &=\frac1\tau\int_0^\tau
 w_t\norm{\dot\rho_t}{\HS}\,\dd t,
 \nonumber\\ 
 B_{\mathrm s}^{(\trn)}(\tau)
 &=\frac1\tau\int_0^\tau
 w_t\norm{\dot\rho_t}{\trn}\,\dd t,
 \nonumber 
\end{align}
and,
\begin{align}
 b_{\mathrm s}^{(\op)}(t)
 &=w_t\norm{\dot\rho_t}{\op},
 \nonumber\\ 
 b_{\mathrm s}^{(\HS)}(t)
 &=w_t\norm{\dot\rho_t}{\HS},
 \nonumber\\ 
 b_{\mathrm s}^{(\trn)}(t)
 &=w_t\norm{\dot\rho_t}{\trn}.
 \nonumber 
\end{align}
Because the same positive scalar weight multiplies each generator
norm, the ordinary Schatten-norm ordering implies
\begin{equation}
 {\tau_{\QSL}^{\mathrm s,(\op)}
 \ge\tau_{\QSL}^{\mathrm s,(\HS)}
 \ge\tau_{\QSL}^{\mathrm s,(\trn)}.}
 \nonumber 
\end{equation}
Consequently, the strongest among these superfidelity
branches is the operator-norm QSL~\cite{WuYu2020,Osan2026},
\begin{equation}
 {\tau_{\QSL}^{\mathrm s,\,unif}
 =\tau_{\QSL}^{\mathrm s,(\op)}.}
 \nonumber 
\end{equation}

\section{Qubits: exact algebraic relations}
\label{sec:qubits}

Dimension two is special because the Bures fidelity and the superfidelity coincide for all pairs of density matrices~\cite{Jozsa1994,Miszczak2009, Mendo2008}.  This allows a direct comparison of the denominators without any ambiguity from the endpoint fidelity.

\subsection{Equality of Bures fidelity and superfidelity}

For a $2\times2$ density matrix $\rho$ with $\Tr\rho=1$~\cite{Jozsa1994,Hubner1992},
\begin{equation}
 1-\Tr\rho^2=2\det\rho.
 \label{eq:puritydet}
\end{equation}
The qubit Bures fidelity can be written as~\cite{Miszczak2009, Mendo2008}
\begin{equation}
 \FB(\rho_0,\rho_t)
 =\Tr(\rho_0\rho_t)
 +2\sqrt{\det\rho_0\det\rho_t}.
 \label{eq:qubitburesdet}
\end{equation}
Using Eq.~\eqref{eq:puritydet},
\begin{equation}
 {\FB(\rho_0,\rho_t)=\Fs(\rho_0,\rho_t)}
 \qquad(d=2).
 \nonumber 
\end{equation}
Thus every Bures and superfidelity QSL considered below has the same numerator,
\begin{equation}
 1-\FB(\tau)=1-\Fs(\tau).
 \nonumber 
\end{equation}

\subsection{Closed form of the Bures-fidelity derivative operator}
\label{subsec:OmegaQubitProof}

Assume first that both $\rho_0$ and $\rho_t$ are full rank.  Define
\begin{equation}
 a_t
 =\sqrt{\frac{\det\rho_0}{\det\rho_t}}
 =\sqrt{\frac{1-\Tr\rho_0^2}{1-\Tr\rho_t^2}}.
 \label{eq:aqubit}
\end{equation}
Differentiating the determinant form of the qubit fidelity already suggests the combination that will appear. 
For a $2\times2$ matrix $A$, $\operatorname{adj}(A)$ denotes the \emph{matrix adjugate}; it is unrelated to the Hermitian adjoint $A^\dagger$. Since
\begin{equation}
 \operatorname{adj}(A)=(\Tr A)\id-A
 \nonumber
\end{equation}
for $2\times2$ matrices, a trace-one density operator satisfies
\begin{equation}
 \operatorname{adj}(\rho_t)=\id-\rho_t.
 \nonumber 
\end{equation}
Therefore, along a trace-preserving tangent,
\begin{equation}
 \frac{\dd}{\dd t}\det\rho_t
 =\Tr[(\id-\rho_t)\dot\rho_t].
 \nonumber 
\end{equation}
Differentiation of Eq.~\eqref{eq:qubitburesdet} then gives
\begin{equation}
 \dot\FB(t)
 =\Tr\left\{
 \left[\rho_0+a_t(\id-\rho_t)\right]\dot\rho_t
 \right\}.
 \label{eq:FqubitOmega}
\end{equation}
Equation~\eqref{eq:FqubitOmega} alone, however, determines a representative of the differential on the trace-one affine space only up to addition of a scalar multiple of $\id$, because $\Tr\dot\rho_t=0$.  Therefore the exact matrix identity for the specific operator $\Omega_t$ defined in Eq.~\eqref{eq:OmegaDef} should be established independently.

For any positive definite $2\times2$ matrix $X$, Cayley--Hamilton gives the elementary square-root identity
\begin{equation}
 \sqrt X
 =\frac{X+\sqrt{\det X}\,\id}
 {\sqrt{\Tr X+2\sqrt{\det X}}}.
 \label{eq:sqrt2x2}
\end{equation}
Writing $g=\Tr\sqrt X=\sqrt{\Tr X+2\sqrt{\det X}}$, Eq.~\eqref{eq:sqrt2x2} implies
\begin{equation}
 gX^{-1/2}
 =\id+\frac{\operatorname{adj}X}{\sqrt{\det X}}.
 \nonumber 
\end{equation}
Now set $X=X_t=\sqrt{\rho_0}\rho_t\sqrt{\rho_0}$.  For invertible matrices, $\operatorname{adj}(ABC)=\operatorname{adj}(C)\operatorname{adj}(B)\operatorname{adj}(A)$ and $A\operatorname{adj}(A)=(\det A)\id$.  Hence
\begin{equation}
 \sqrt{\rho_0}\,\operatorname{adj}(X_t)\sqrt{\rho_0}
 =(\det\rho_0)\operatorname{adj}(\rho_t),
 \nonumber 
\end{equation}
while
\begin{equation}
 \det X_t=(\det\rho_0)(\det\rho_t).
 \nonumber
\end{equation}
Substitution into Eq.~\eqref{eq:OmegaDef} therefore gives the exact operator identity
\begin{align}
 \Omega_t
 &=\rho_0
 +\sqrt{\frac{\det\rho_0}{\det\rho_t}}
 \operatorname{adj}(\rho_t) \nonumber\\
 &={\rho_0+a_t(\id-\rho_t)}.
 \label{eq:OmegaQubit}
\end{align}
Thus Eq.~\eqref{eq:FqubitOmega} is not merely an equality of trace pairings: it is generated by the same positive operator $\Omega_t$ obtained from the general Bures derivative formula.  Rank-deficient cases are obtained by the support/limit prescriptions discussed in Appendix~\ref{app:rank}; the exactly pure initial state is most cleanly treated in its own rank sector.

Because $\rho_0\ge0$, $\id-\rho_t\ge0$, and $a_t\ge0$, Eq.~\eqref{eq:OmegaQubit} makes $\Omega_t\ge0$ manifest.  Taking the trace,
\begin{equation}
 {
 \norm{\Omega_t}{\trn}
 =\Tr\Omega_t
 =1+a_t.}
 \nonumber 
\end{equation}
The last equality uses $\Tr(\id-\rho_t)=2-1=1$, and is therefore dimension specific.

\subsection{Bloch representation and norms of \texorpdfstring{$\Omega_t$}{Omega t}}

Write
\begin{equation}
 \rho_0=\frac12(\id+\bm r_0\cdot\bm\sigma),
 \qquad
 \rho_t=\frac12(\id+\bm r_t\cdot\bm\sigma).
 \nonumber 
\end{equation}
Equation~\eqref{eq:OmegaQubit} becomes
\begin{equation}
 \Omega_t
 =\frac12\left[
 T_t\id+(\bm r_0-a_t\bm r_t)\cdot\bm\sigma
 \right],
 \nonumber 
\end{equation}
where
\begin{equation}
 T_t=1+a_t,
 \qquad
 d_t=\abs{\bm r_0-a_t\bm r_t}.
 \nonumber 
\end{equation}
The eigenvalues of $\Omega_t$ are
\begin{equation}
 \omega_\pm=\frac{T_t\pm d_t}{2}.
 \nonumber 
\end{equation}
Positivity implies
\begin{equation}
 0\le d_t\le T_t.
 \nonumber 
\end{equation}
It follows that
\begin{align}
 \norm{\Omega_t}{\trn}&=T_t,
 \label{eq:OtrQ}\\
 \norm{\Omega_t}{\HS}&=\sqrt{\frac{T_t^2+d_t^2}{2}},
 \label{eq:OhsQ}\\
 \norm{\Omega_t}{\op}&=\frac{T_t+d_t}{2}.
 \label{eq:OopQ}
\end{align}

\subsection{Norms of a qubit tangent}

Every trace-preserving Hermitian qubit tangent can be written as
\begin{equation}
 \dot\rho_t=\frac12\dot{\bm r}_t\cdot\bm\sigma.
 \nonumber
\end{equation}
Its eigenvalues are $\pm |\dot{\bm r}_t|/2$, so its two singular values are equal.  Defining
\begin{equation}
 v_t=\norm{\dot\rho_t}{\op}=\frac{|\dot{\bm r}_t|}{2},
 \nonumber 
\end{equation}
we have the exact identities
\begin{equation}
 {
 \norm{\dot\rho_t}{\HS}=\sqrt2\,v_t,
 \qquad
 \norm{\dot\rho_t}{\trn}=2v_t.}
 \label{eq:qubittangentnorms}
\end{equation}
These relations hold for any differentiable qubit trajectory, independently of the dynamical model.

\subsection{Collapse of the direct von Neumann bound for qubits}
\label{subsec:QubitVNcollapse}

For every Hermitian trace-preserving qubit tangent, Eq.~\eqref{eq:qubittangentnorms} implies that the two singular values are equal,
\begin{equation}
 \lambda_1(t)=\lambda_2(t)=v_t.
 \nonumber
\end{equation}
Therefore the direct Bures von Neumann rate bound becomes
\begin{align}
 b_{\mathrm B}^{(\mathrm{VN})}(t)
 &=\omega_+(t)v_t+\omega_-(t)v_t \nonumber\\
 &=\Tr\Omega_t\,v_t
 =\norm{\Omega_t}{\trn}\norm{\dot\rho_t}{\op}
 =b_{\mathrm B}^{(\op)}(t).
 \nonumber 
\end{align}
Hence
\begin{equation}
 {
 \tau_{\QSL}^{\mathrm B,(\mathrm{VN})}
 =\tau_{\QSL}^{\mathrm B,(\op)}
 \qquad(d=2).}
 \nonumber 
\end{equation}
Thus the step $\sum_i\omega_i\lambda_i\le\lambda_1\sum_i\omega_i$ introduces \emph{no} additional loss for a qubit.  This is a singular-value degeneracy statement and is logically distinct from the Bures--superfidelity equality discussed below.

Because the Bures fidelity and superfidelity are identical for all
qubits, the endpoint displacements coincide.  Moreover, using the
exact qubit identity $\Tr\Omega_t=T_t=1+a_t$ and the published
operator-superfidelity majorant, we obtain
\begin{equation}
 b_{\mathrm B}^{(\op)}(t)
 =T_tv_t
 =b_{\mathrm s}^{(\op)}(t).
 \nonumber 
\end{equation}
The equality between the two operator QSLs therefore holds for
arbitrary regular qubit trajectories, including noncommuting ones.

\begin{theorem}[Qubit equivalence]
\label{thm:QubitCollapse}
For every regular qubit trajectory for which the above QSLs
are well defined,
\begin{equation}
 {
 \tau_{\QSL}^{\mathrm B,(\mathrm{VN})}
 =\tau_{\QSL}^{\mathrm B,(\op)}
 =\tau_{\QSL}^{\mathrm s,(\op)}.}
 \nonumber 
\end{equation}
The first equality follows from the twofold degeneracy of the tangent
singular values; the second additionally uses $\FB=\Fs$ and
$\Omega_t=\rho_0+a_t(\id-\rho_t)$ in the full-rank qubit sector,
with the appropriate support/limiting interpretation elsewhere.
\end{theorem}

\subsection{The three Bures integrands and their ordering for qubits}
\label{subsec:BuresQubitOrder}

Substitution of Eqs.~\eqref{eq:OtrQ}--\eqref{eq:OopQ} and \eqref{eq:qubittangentnorms} into the mixed-state Bures bounds gives
\begin{align}
 b_{\mathrm B}^{(\op)}(t)
 &=T_tv_t,
 \label{eq:bBopQ}\\
 b_{\mathrm B}^{(\HS)}(t)
 &=\sqrt{T_t^2+d_t^2}\,v_t,
 \label{eq:bBhsQ}\\
 b_{\mathrm B}^{(\trn)}(t)
 &=(T_t+d_t)v_t.
 \label{eq:bBtrQ}
\end{align}
Using $0\le d_t\le T_t$,
\begin{equation}
 T_t
 \le\sqrt{T_t^2+d_t^2}
 \le T_t+d_t.
 \nonumber
\end{equation}
Therefore
\begin{equation}
 b_{\mathrm B}^{(\op)}(t)
 \le b_{\mathrm B}^{(\HS)}(t)
 \le b_{\mathrm B}^{(\trn)}(t).
 \label{eq:BuresIntegrandOrderQ}
\end{equation}
After integration,
\begin{equation}
 {
 \tau_{\QSL}^{\mathrm B,(\op)}
 \ge
 \tau_{\QSL}^{\mathrm B,(\HS)}
 \ge
 \tau_{\QSL}^{\mathrm B,(\trn)}
 \qquad(d=2).}
 \label{eq:BuresQSLOrderQ}
\end{equation}
Hence, although the three Schatten descendants are not universally ordered in higher dimension, for qubits their maximum is the operator branch. 

\subsection{Direct comparison with the published superfidelity branches}
\label{subsec:directcompare}

For qubits the published superfidelity integrands become, using $w_t=T_t$ and Eq.~\eqref{eq:qubittangentnorms},
\begin{align}
 b_{\mathrm s}^{(\op)}(t)
 &=T_tv_t,
 \nonumber\\ 
 b_{\mathrm s}^{(\HS)}(t)
 &=\sqrt2\,T_tv_t,
 \nonumber\\ 
 b_{\mathrm s}^{(\trn)}(t)
 &=2T_tv_t.
 \nonumber 
\end{align}
Comparison with Eqs.~\eqref{eq:bBopQ}--\eqref{eq:bBtrQ} gives the first exact identity,
\begin{equation}
 {
 b_{\mathrm B}^{(\op)}(t)
 =b_{\mathrm s}^{(\op)}(t),}
 \nonumber 
\end{equation}
for every regular qubit trajectory.  Since the endpoint fidelities also coincide,
\begin{equation}
 {
 \tau_{\QSL}^{\mathrm B,(\op)}
 =\tau_{\QSL}^{\mathrm s,(\op)}
 \qquad(d=2).}
 \nonumber 
\end{equation}
This statement is universal \emph{within the qubit setting}; it is not a general-dimensional identity.

For the other branches, $d_t\le T_t$ gives
\begin{align}
 \sqrt{T_t^2+d_t^2}
 &\le \sqrt2\,T_t,
 \nonumber\\ 
 T_t+d_t
 &\le2T_t.
 \nonumber 
\end{align}
Thus
\begin{align}
 b_{\mathrm B}^{(\HS)}(t)
 &\le b_{\mathrm s}^{(\HS)}(t),
 \label{eq:HSintegrandcompare}\\
 b_{\mathrm B}^{(\trn)}(t)
 &\le b_{\mathrm s}^{(\trn)}(t).
 \label{eq:Trintegrandcompare}
\end{align}
After time averaging and using the common numerator,
\begin{equation}
 {
 \tau_{\QSL}^{\mathrm B,(\HS)}
 \ge
 \tau_{\QSL}^{\mathrm s,(\HS)},
 \qquad
 \tau_{\QSL}^{\mathrm B,(\trn)}
 \ge
 \tau_{\QSL}^{\mathrm s,(\trn)}.}
 \label{eq:BuresStrongerHSandTr}
\end{equation}
The strongest QSL is therefore the same for both families: the improvements concern only the HS and trace branches, not their maximum.
For a genuinely mixed qubit in the interior of the Bloch ball, $\Omega_t$ is positive definite, so $d_t<T_t$.  Whenever $v_t>0$, the inequalities in Eqs.~\eqref{eq:HSintegrandcompare} and \eqref{eq:Trintegrandcompare} are then strict.

There is no universal ordering between $b_{\mathrm B}^{(\trn)}$ and $b_{\mathrm s}^{(\HS)}$.  Indeed,
\begin{equation}
 b_{\mathrm B}^{(\trn)}\le b_{\mathrm s}^{(\HS)}
 \quad\Longleftrightarrow\quad
 \frac{d_t}{T_t}\le\sqrt2-1.
 \nonumber 
\end{equation}

\section{Damped Jaynes--Cummings model: closed mixed-state Bures bounds}
\label{sec:JC}

We now apply the general construction to the damped Jaynes--Cummings model considered in Ref.~~\cite{Osan2026}.
This step has two purposes.  First, it turns the abstract derivative operator $\Omega_t$ into elementary scalar functions and therefore provides a stringent check of the mixed-state derivation.  Second, because the reduced system is a qubit, the exact identity $F_{\mathrm B}=F_{\mathrm s}$ applies and the comparison with the published superfidelity curves becomes completely algebraic before any numerical calculation is performed.

\subsection{Dynamics and initial state family}

We consider the exactly solvable damped Jaynes–Cummings model, whose reduced dynamics is generated by~\cite{Breuer1999,Breuer2007}
\begin{equation}
L_t(\rho_t)
 =\gamma_t\left(
 \sigma_-\rho_t\sigma_+
 -\frac12\{\sigma_+\sigma_-,\rho_t\}
 \right),
 \nonumber 
\end{equation}
with the Lorentzian reservoir spectral density and the survival amplitude $q_t$ specified in Ref.~\cite{Osan2026}.  In the weak-coupling sector $0<\gamma_0<\lambda/2$, $q_t$ is real, positive, and monotonically decreasing.  In the strong-coupling sector $\gamma_0>\lambda/2$, $q_t$ is damped and oscillatory and can cross zero~\cite{Breuer1999,Breuer2007,Osan2026}.

We use precisely the mixed initial family employed for the superfidelity plots of Ref.~\cite{Osan2026},
\begin{equation}
 \rho_0=\frac p2\id+(1-p)|1\rangle\langle1|,
 \qquad 0\le p\le1.
 \label{eq:JCinitial}
\end{equation}
It is convenient to define
\begin{equation}
 c\doteq 2-p,
 \qquad
 Q_t\doteq |q_t|,
 \qquad
 u_t\doteq Q_t^2.
 \nonumber 
\end{equation}
In the ordered basis $\{|0\rangle,|1\rangle\}$,
\begin{equation}
 \rho_0=
 \begin{pmatrix}
 p/2&0\\
 0&c/2
 \end{pmatrix},
 \qquad
 \rho_t=
 \begin{pmatrix}
 1-cu_t/2&0\\
 0&cu_t/2
 \end{pmatrix}.
 \label{eq:JCrhos}
\end{equation}
Thus the entire trajectory lies on the $z$ axis of the Bloch ball.  At all differentiability points of $Q_t$,
\begin{equation}
 \dot\rho_t
 =\frac c2\dot u_t
 \begin{pmatrix}-1&0\\0&1\end{pmatrix},
 \nonumber 
\end{equation}
and its two singular values are equal.  Writing
\begin{equation}
 v_t\doteq\norm{\dot\rho_t}{\op}
 =\frac c2|\dot u_t|
 =cQ_t|\dot Q_t|,
 \nonumber 
\end{equation}
we therefore have
\begin{equation}
 \norm{\dot\rho_t}{\HS}=\sqrt2\,v_t,
 \qquad
 \norm{\dot\rho_t}{\trn}=2v_t.
 \label{eq:JCtangentnorms}
\end{equation}
These are the same norm relations obtained directly from the reduced dynamics in Ref.~\cite{Osan2026}.

\subsection{Exact fidelity, purity ratio, and derivative operator}

For the diagonal states in Eq.~\eqref{eq:JCrhos}, the Bures fidelity can be evaluated without diagonalizing a noncommuting product.  One finds
\begin{align}
 g_t
 &=\frac12\left[
 \sqrt{p(2-cu_t)}+cQ_t
 \right],
 \nonumber\\ 
 F_{\mathrm B}(t)
 &=\frac14\left[
 \sqrt{p(2-cu_t)}+cQ_t
 \right]^2.
 \label{eq:JCFB}
\end{align}
Because the system is a qubit, Eq.~\eqref{eq:JCFB} is also exactly the superfidelity of the same pair of states.  Consequently, the common endpoint numerator is
\begin{equation}
 {
 \begin{aligned}
 N(\tau)
 &\doteq 1-F_{\mathrm B}(\tau)=1-F_{\mathrm s}(\tau)\\
 &=\frac c2\left[
 1-(1-p)u_\tau
 -Q_\tau\sqrt{p(2-cu_\tau)}
 \right].
 \end{aligned}}
 \label{eq:JCNumerator}
\end{equation}
Equation~\eqref{eq:JCNumerator} is algebraically equivalent to the numerator of the published superfidelity expression for the same initial family.

The initial and instantaneous purities are
\begin{align}
 P_0&=1-p+\frac{p^2}{2}, \nonumber\\
 P_t&=1-cu_t+\frac{c^2u_t^2}{2},
 \nonumber
\end{align}
so the qubit coefficient defined in Eq.~\eqref{eq:aqubit} becomes, for $p>0$ and $Q_t>0$,
\begin{equation}
 a_t
 =\sqrt{\frac{p}{u_t(2-cu_t)}}
 =\frac{\sqrt p}{Q_t\sqrt{2-cu_t}}.
 \nonumber 
\end{equation}
For compactness let
\begin{equation}
 S_t\doteq\sqrt{2-cu_t},
 \qquad
 R_t\doteq 1-cu_t.
 \nonumber 
\end{equation}
The latter is exactly the $z$ component of the time-dependent Bloch vector.

Using the qubit identity $\Omega_t=\rho_0+a_t(\id-\rho_t)$ gives a diagonal derivative operator,
\begin{equation}
 \Omega_t=
 \begin{pmatrix}
 \omega_g(t)&0\\
 0&\omega_e(t)
 \end{pmatrix},
 \nonumber 
\end{equation}
with
\begin{align}
 \omega_g(t)
 &=\frac12\left[
 p+\frac{c\sqrt p\,Q_t}{S_t}
 \right],
 \nonumber\\ 
 \omega_e(t)
 &=\frac12\left[
 c+\frac{\sqrt p\,S_t}{Q_t}
 \right].
 \nonumber 
\end{align}
For $0<Q_t\le1$ one has
\begin{equation}
 \omega_e(t)\ge\omega_g(t)\ge0.
 \nonumber 
\end{equation}
Indeed, defining
\begin{equation}
 T_t\doteq\omega_e+\omega_g=1+a_t,
 \qquad
 \Delta_t\doteq\omega_e-\omega_g
 =1-p+a_tR_t,
 \nonumber 
\end{equation}
we have $0\le\Delta_t\le T_t$.  The nontrivial inequality $\Delta_t\ge0$ follows immediately when $R_t\ge0$; when $R_t<0$, squaring the equivalent positive quantities reduces the statement to
\begin{equation}
 (u_t-1)(p-cu_t)\ge0,
 \nonumber
\end{equation}
which holds because $u_t\le1$ and $cu_t>1\ge p$ in that sector.

The norms of $\Omega_t$ therefore take the particularly transparent form
\begin{align}
 \norm{\Omega_t}{\trn}&=T_t, \nonumber\\
 \norm{\Omega_t}{\HS}&=\sqrt{\frac{T_t^2+\Delta_t^2}{2}}, \nonumber\\
 \norm{\Omega_t}{\op}&=\frac{T_t+\Delta_t}{2}.
 \nonumber 
\end{align}
It is useful to introduce the dimensionless spectral-anisotropy parameter
\begin{equation}
 \chi_t\doteq\frac{\Delta_t}{T_t},
 \qquad 0\le\chi_t\le1.
 \nonumber 
\end{equation}
For every strictly mixed initial state $p>0$, $\chi_0=0$ because $\Omega_0=\id$.  Along a trajectory approaching $Q_t=0$, $\chi_t\to1$.  For the exactly pure case $p=0$, one instead has $\Omega_t=|1\rangle\langle1|$ on the regular part of the trajectory and hence $\chi_t=1$; the limit $p\to0^+$ is therefore nonuniform at the initial point, reflecting the change of rank of $\rho_0$.

\subsection{Closed instantaneous Bures bounds and their relation to superfidelity}
\label{subsec:JCweights}

Applying Eqs.~\eqref{eq:bBopQ}--\eqref{eq:bBtrQ} with $d_t=\Delta_t$ yields, whenever $b_{\mathrm B}^{(\op)}>0$,
\begin{equation}
 {
 \frac{b_{\mathrm B}^{(\HS)}}{b_{\mathrm B}^{(\op)}}
 =\sqrt{1+\chi_t^2},
 \qquad
 \frac{b_{\mathrm B}^{(\trn)}}{b_{\mathrm B}^{(\op)}}
 =1+\chi_t.}
 \nonumber 
\end{equation}
Thus the departure of the HS and trace branches from the operator branch is controlled by a single scalar measuring the spectral anisotropy of the Bures derivative operator.

For numerical work it is preferable to remove the explicit $1/Q_t$ factors in $a_t$ and $\omega_e$.  Multiplying by the tangent norm before evaluating the limit gives the stable path-weight representation
\begin{equation}
 b_{\mathrm B}^{(q)}(t)
 =c|\dot Q_t|W_q(Q_t;p),
 \qquad q\in\{\op,\HS,\trn\},
 \nonumber 
\end{equation}
where
\begin{align}
 W_{\op}(Q;p)
 &=Q+\frac{\sqrt p}{\sqrt{2-cQ^2}},
 \nonumber\\ 
 W_{\HS}(Q;p)
 &=\left\{
 \left[Q+\frac{\sqrt p}{\sqrt{2-cQ^2}}\right]^2
 \right.\nonumber\\[-1mm]
 &\qquad\left.
 +\left[(1-p)Q
 +\frac{\sqrt p(1-cQ^2)}{\sqrt{2-cQ^2}}
 \right]^2
 \right\}^{1/2},
 \nonumber\\ 
 W_{\trn}(Q;p)
 &=cQ+\sqrt p\sqrt{2-cQ^2}.
 \nonumber 
\end{align}
The corresponding denominators are simply
\begin{equation}
 B_{\mathrm B}^{(q)}(\tau)
 =\frac c\tau\int_0^\tau
 |\dot Q_t|W_q(Q_t;p)\,\dd t.
 \label{eq:JCBweighted}
\end{equation}
These formulas are finite at $Q=0$ even though $\Omega_t$ itself develops a singular one-sided limit when a full-rank trajectory reaches the boundary.

The comparison with the published $F_{\mathrm s}$ bounds is immediate.  Their weight is $1+a_t=T_t$, while Eq.~\eqref{eq:JCtangentnorms} fixes the three tangent-norm ratios.  Therefore
\begin{align}
 b_{\mathrm s}^{(\op)}(t)&=b_{\mathrm B}^{(\op)}(t),
 \label{eq:JCsopBop}\\
 b_{\mathrm s}^{(\HS)}(t)&=\sqrt2\,b_{\mathrm B}^{(\op)}(t),
 \nonumber\\ 
 b_{\mathrm s}^{(\trn)}(t)&=2b_{\mathrm B}^{(\op)}(t).
 \nonumber 
\end{align}
Therefore the operator-generator Bures denominator is \emph{exactly} the denominator used in Eq.~(52) and Figs.~3 and 4 of Ref.~\cite{Osan2026}.  Since the numerators also coincide, those published operator-norm superfidelity curves are simultaneously the mixed-state Bures operator-norm curves derived here:
\begin{equation}
 {
 \tau_{\QSL}^{\mathrm B,(\op)}(p,\gamma_0,\lambda,\tau)
 =
 \tau_{\QSL}^{\mathrm s,(\op)}(p,\gamma_0,\lambda,\tau).}
 \label{eq:JCexactOpCurve}
\end{equation}
This is a model realization of the general qubit identity proved in Sec.~\ref{sec:qubits}, not an accidental feature of the Jaynes--Cummings dynamics.

The pointwise and integrated ordering relations follow directly from Eqs.~\eqref{eq:BuresIntegrandOrderQ}, \eqref{eq:BuresQSLOrderQ}, and \eqref{eq:BuresStrongerHSandTr}.

For this qubit trajectory the published superfidelity branches themselves satisfy the exact scaling relations
\begin{equation}
 \tau_{\QSL}^{\mathrm s,(\HS)}
 =\frac{\tau_{\QSL}^{\mathrm s,(\op)}}{\sqrt2},
 \qquad
 \tau_{\QSL}^{\mathrm s,(\trn)}
 =\frac{\tau_{\QSL}^{\mathrm s,(\op)}}{2}.
 \label{eq:JCsuperScaling}
\end{equation}
No universal ordering follows between $\tau_{\QSL}^{\mathrm B,(\trn)}$ and $\tau_{\QSL}^{\mathrm s,(\HS)}$; their relative size depends on the weighted history of $\chi_t$.

\subsection{Initial point, boundary approach, and rank-changing times}

The model makes the regularity discussion of Appendix~\ref{app:rank} concrete.  For every fixed $p>0$, the initial state is full rank and
\begin{equation}
 Q_0=1,
 \qquad
 a_0=1,
 \qquad
 \Omega_0=\id,
 \qquad
 \chi_0=0.
 \nonumber 
\end{equation}
Consequently, although the three Bures estimates use different Schatten pairs, their instantaneous majorants coincide at the initial point:
\begin{equation}
 b_{\mathrm B}^{(\op)}(0)
 =b_{\mathrm B}^{(\HS)}(0)
 =b_{\mathrm B}^{(\trn)}(0)
 =2v_0.
 \nonumber 
\end{equation}
In this model $v_0=0$, but the equality of the leading norm factors remains important for the weak-coupling expansion below.

For $p>0$ and $Q\to0^+$,
\begin{equation}
 a_t\sim\frac{\sqrt{p/2}}{Q_t},
 \nonumber
 \end{equation}
so the full-rank expression for $\Omega_t$ becomes singular.  Nevertheless, the products entering the QSL have finite one-sided limits,
\begin{align}
 b_{\mathrm B}^{(\op)}
 &\longrightarrow c\sqrt{\frac p2}\,|\dot Q|,
 \label{eq:JClimitop}\\
 b_{\mathrm B}^{(\HS)}
 &\longrightarrow c\sqrt p\,|\dot Q|,
 \label{eq:JClimiths}\\
 b_{\mathrm B}^{(\trn)}
 &\longrightarrow c\sqrt{2p}\,|\dot Q|.
 \label{eq:JClimittr}
\end{align}
At an actual zero crossing of $q_t$, $\rho_t$ reaches the boundary of the state space and $F_{\mathrm B}(t)$ generally has a cusp as a function of time.  The ordinary derivative need not exist at that isolated instant.  Equations~\eqref{eq:JClimitop}--\eqref{eq:JClimittr} are therefore one-sided limits of the almost-everywhere majorants, not values obtained by inserting the rank-deficient point into Eq.~\eqref{eq:OmegaDef}.  Their finiteness shows explicitly why the integrated QSL remains well defined despite the singular derivative operator.

The exactly pure initial state $p=0$ must again be treated as its own rank sector.  Then $a_t=0$ on the regular part of the trajectory, $\Omega_t=|1\rangle\langle1|$, and
\begin{equation}
 b_{\mathrm B}^{(\HS)}=\sqrt2\,b_{\mathrm B}^{(\op)},
 \qquad
 b_{\mathrm B}^{(\trn)}=2b_{\mathrm B}^{(\op)},
 \nonumber 
\end{equation}
so all three Bures branches coincide pairwise with their superfidelity counterparts.

\subsection{Monotone Markovian sector as a weighted path integral}
\label{subsec:JCMarkov}

When $0<\gamma_0<\lambda/2$, the exact amplitude of the reference model satisfies $q_t>0$ and $\dot q_t<0$ for $t>0$.  Thus $Q_t=q_t$ is monotone and the time integrals in Eq.~\eqref{eq:JCBweighted} can be changed to integrals over $Q$:
\begin{equation}
 B_{\mathrm B}^{(q)}(\tau)
 =\frac c\tau\int_{Q_\tau}^{1}W_q(Q;p)\,\dd Q.
 \label{eq:JCMarkovPath}
\end{equation}
Hence, in the monotone sector the denominator depends only on the endpoints of the one-dimensional path in $Q$, whereas nonmonotonic excursions will add extra positive path length.

The operator branch can be integrated in elementary functions.  Define
\begin{equation}
 \Theta(Q)\doteq\arcsin\left(Q\sqrt{\frac c2}\right).
 \nonumber 
\end{equation}
Then
\begin{equation}
 {
 B_{\mathrm B}^{(\op)}(\tau)
 =\frac c\tau\left[
 \frac{1-Q_\tau^2}{2}
 +\sqrt{\frac pc}\,
 \bigl(\Theta(1)-\Theta(Q_\tau)\bigr)
 \right].}
 \label{eq:JCMarkovBop}
\end{equation}
Because of Eq.~\eqref{eq:JCexactOpCurve}, this is also an exact endpoint form of the published superfidelity operator denominator in the monotone sector.

The exact result above is useful for distinguishing an endpoint limit from an additional approximation.  In the analytical discussion following Eq.~(52), Ref.~\cite{Osan2026} states, for a monotone trajectory with $Q_\tau\to0$, the estimate
\begin{equation}
 B_{\mathrm s}^{(\op)}
 \approx \frac c\tau\left(\frac12+\frac{\sqrt p}{\sqrt2}\right),
 \qquad
 \tau_{\QSL}^{\mathrm s,(\op)}
 \approx\frac{\tau}{1+\sqrt{2p}}.
 \label{eq:referencePlateauEstimate}
\end{equation}
Direct integration of the published Eq.~(52), however, gives Eq.~\eqref{eq:JCMarkovBop}.  Therefore the exact $Q_\tau\to0$ limit is the arcsine expression in Eqs.~\eqref{eq:JCplateauBop} and \eqref{eq:JCplateauQop} below.  Equation~\eqref{eq:referencePlateauEstimate} should consequently be regarded as an additional approximation, not as the exact $Q_\tau\to0$ limit of Eq.~(52).  This distinction is numerically relevant for mixed $p>0$ and is one reason we retain the exact path integral throughout the present analysis.

The trace-norm-generator Bures branch is also elementary.  Introduce
\begin{equation}
 J(Q)\doteq\frac Q2\sqrt{2-cQ^2}
 +\frac1{\sqrt c}\Theta(Q).
 \nonumber 
\end{equation}
Since $J'(Q)=\sqrt{2-cQ^2}$,
\begin{equation}
 {
 B_{\mathrm B}^{(\trn)}(\tau)
 =\frac c\tau\left[
 \frac c2(1-Q_\tau^2)
 +\sqrt p\bigl(J(1)-J(Q_\tau)\bigr)
 \right].}
 \label{eq:JCMarkovBtr}
\end{equation}
The HS denominator remains a one-dimensional quadrature,
\begin{equation}
 B_{\mathrm B}^{(\HS)}(\tau)
 =\frac c\tau\int_{Q_\tau}^{1}W_{\HS}(Q;p)\,\dd Q,
 \nonumber 
\end{equation}
which is already well suited to high-accuracy numerical evaluation.

For $p=0$, Eqs.~\eqref{eq:JCNumerator} and
\eqref{eq:JCMarkovPath} immediately recover the exact
Markovian pure-state plateaus of
Refs.~\cite{DeffnerLutz2013,Osan2026}, with the
Bures operator-norm QSL being tight:
\begin{equation}
 \tau_{\QSL}^{\mathrm B,(\op)}=\tau,
 \qquad
 \tau_{\QSL}^{\mathrm B,(\HS)}=\frac\tau{\sqrt2},
 \qquad
 \tau_{\QSL}^{\mathrm B,(\trn)}=\frac\tau2.
 \label{eq:JCpurePlateaus}
\end{equation}

For a fixed mixed $p>0$, a useful limiting plateau is obtained when the monotone decay is sufficiently strong that $Q_\tau\to0$.  Let
\begin{equation}
 \theta_p\doteq\arcsin\sqrt{\frac c2},
 \qquad
 x_p\doteq\sqrt{\frac pc}\,\theta_p.
 \nonumber 
\end{equation}
Then $N(\tau)\to c/2$ and Eqs.~\eqref{eq:JCMarkovBop} and \eqref{eq:JCMarkovBtr} give
\begin{align}
 B_{\mathrm B}^{(\op)}&\longrightarrow
 \frac c\tau\left(\frac12+x_p\right),
 \label{eq:JCplateauBop}\\
 B_{\mathrm B}^{(\trn)}&\longrightarrow
 \frac c\tau\left(1+x_p\right),
 \nonumber 
\end{align}
so that
\begin{align}
 {
 \tau_{\QSL}^{\mathrm B,(\op)}
 \longrightarrow
 \frac{\tau}{1+2x_p},}
 \label{eq:JCplateauQop}\\
 {
 \tau_{\QSL}^{\mathrm B,(\trn)}
 \longrightarrow
 \frac{\tau}{2(1+x_p)}.}
 \nonumber 
\end{align}
The HS plateau is bounded between these two Bures values by Eq.~\eqref{eq:BuresQSLOrderQ}.  The corresponding published superfidelity plateaus satisfy the exact scaling in Eq.~\eqref{eq:JCsuperScaling}.  These expressions provide parameter-free analytic targets for any numerical reproduction of the plateau region.

\subsection{Very weak coupling: coalescence of the three mixed-Bures branches}
\label{subsec:JCweak}

The very weak-coupling limit displays a behavior that is not obvious from the final QSL formulas.  For fixed $p\in(0,1]$, Ref.~\cite{Osan2026} gives the uniform expansion
\begin{equation}
 q(t)=1-\frac{\gamma_0}{2}\mathcal A(t)+O(\gamma_0^2),
 \qquad
 \mathcal A(t)\doteq t-\frac{1-e^{-\lambda t}}{\lambda}.
 \nonumber 
\end{equation}
Thus
\begin{equation}
 1-u_\tau
 =\gamma_0\mathcal A(\tau)+O(\gamma_0^2).
 \nonumber 
\end{equation}
Expanding the common fidelity numerator \eqref{eq:JCNumerator} about $u_\tau=1$ gives the cancellation of the linear term,
\begin{equation}
 N(\tau)
 =\frac{c}{4p}\gamma_0^2\mathcal A(\tau)^2
 +O(\gamma_0^3).
 \nonumber 
\end{equation}
At the same time, $\Omega_t=\id+O(\gamma_0)$ and $\chi_t=O(\gamma_0)$ on the fixed interval.  Hence all three Bures denominators have the same leading term,
\begin{equation}
 B_{\mathrm B}^{(\op)}
 =B_{\mathrm B}^{(\HS)}
 =B_{\mathrm B}^{(\trn)}
 =\frac{c\gamma_0}{\tau}\mathcal A(\tau)
 +O(\gamma_0^2),
 \label{eq:JCBweak}
\end{equation}
where equality in Eq.~\eqref{eq:JCBweak} means equality of the displayed leading asymptotic coefficients, not exact equality at finite coupling.  Therefore
\begin{equation}
 {
 \tau_{\QSL}^{\mathrm B,(\op)}
 =\tau_{\QSL}^{\mathrm B,(\HS)}
 =\tau_{\QSL}^{\mathrm B,(\trn)}
 =\frac{\tau\gamma_0}{4p}\mathcal A(\tau)
 +O(\gamma_0^2).}
 \nonumber 
\end{equation}
Thus, for every fixed genuinely mixed initial state, the three mixed-Bures QSLs coalesce to leading order as $\gamma_0\to0^+$.  This is a direct consequence of $\Omega_0=\id$.

The published superfidelity operator branch has the same expansion because it is identical to the Bures operator branch.  By contrast, Eq.~\eqref{eq:JCsuperScaling} gives
\begin{equation}
 \tau_{\QSL}^{\mathrm s,(\HS)}
 \sim\frac1{\sqrt2}\tau_{\QSL}^{\mathrm B,(\op)},
 \qquad
 \tau_{\QSL}^{\mathrm s,(\trn)}
 \sim\frac12\tau_{\QSL}^{\mathrm B,(\op)}.
 \nonumber 
\end{equation}
Consequently,
\begin{equation}
 \frac{\tau_{\QSL}^{\mathrm B,(\HS)}}
 {\tau_{\QSL}^{\mathrm s,(\HS)}}\longrightarrow\sqrt2,
 \qquad
 \frac{\tau_{\QSL}^{\mathrm B,(\trn)}}
 {\tau_{\QSL}^{\mathrm s,(\trn)}}\longrightarrow2
 \quad(\gamma_0\to0^+,\ p>0).
 \nonumber 
\end{equation}
The pure case $p=0$ is singular with respect to this expansion: its numerator is already first order in the state displacement and the three familiar pure-state plateaus \eqref{eq:JCpurePlateaus} are recovered instead.

\subsection{Non-Markovian regime: weighted total variation}
\label{subsec:JCnonMarkov}

Equation~\eqref{eq:JCBweighted} remains the most useful representation when $\gamma_0>\lambda/2$.  Each denominator is a weighted total variation of $Q_t$,
\begin{equation}
 B_{\mathrm B}^{(q)}(\tau)
 =\frac c\tau\int_0^\tau
 W_q(Q_t;p)\,|\dd Q_t|,
 \label{eq:JCvariation}
\end{equation}
with nonnegative weights depending only on the instantaneous coordinate $Q_t$.  If two trajectories have the same endpoints but one contains additional reversals in $Q$, every retraced segment contributes additional positive length to Eq.~\eqref{eq:JCvariation}.  The numerator \eqref{eq:JCNumerator}, by contrast, depends only on $Q_\tau$.  This is the direct mixed-state Bures analogue of the total-variation interpretation used in Ref.~\cite{Osan2026} to explain the decrease of the pure-state Bures QSL in the non-Markovian regime.

For the operator branch, Eq.~\eqref{eq:JCsopBop} shows that the weighted path length is exactly the published superfidelity path length for this qubit family.  Hence every plateau, revival-induced decrease, or other feature of the operator-norm curves in Figs.~3 and 4 of Ref.~\cite{Osan2026} must be reproduced identically by the mixed-state Bures operator branch.  The HS and trace Bures curves are new within the present construction, but their allowed positions are already constrained analytically by Eqs.~\eqref{eq:BuresQSLOrderQ} and \eqref{eq:BuresStrongerHSandTr}.  These relations provide stringent pointwise and integrated checks for the numerical calculations to follow.

\section{Numerical results in the damped Jaynes--Cummings model}
\label{sec:numerics}

The analytic results above make the numerical stage a verification problem rather than an exploratory one.  Because the model is a qubit, the direct Bures VN QSL equals the Bures operator branch and the published superfidelity operator branch by Theorem~\ref{thm:QubitCollapse}; it therefore requires no additional numerical curve.  We evaluate the six Schatten QSL branches for exactly the mixed initial family of Eq.~\eqref{eq:JCinitial} and use the parameter choices employed in the reference plots, namely $\tau=1$, $\omega_0=1$, and $\lambda=20$ or $50$ \cite{Osan2026}.  The time integrals are evaluated from the nonsingular path weights $W_q(Q;p)$ derived in Sec.~\ref{sec:JC}, rather than by forming the apparently singular ratio $a_t$ at zeros of $Q_t=|q_t|$.   The numerical implementation was checked against the analytical identities and inequalities on parameter grids.

\subsection{Numerical setup}

Here $\omega_0$ denotes the fixed reference frequency scale, distinct from the time-dependent spectral eigenvalues $\omega_i(t)$ of $\Omega_t$.  For each value of $\gamma_0/\omega_0$ we evaluate the exact amplitude $q_t$ and its derivative and integrate
\begin{equation}
 B_{\mathrm B}^{(q)}(\tau)
 =\frac{2-p}{\tau}\int_0^\tau
 |\dot q_t|\,W_q(|q_t|;p)\,\dd t.
 \nonumber 
\end{equation}

Here $q\in\{\mathrm{op},\mathrm{HS},\mathrm{tr}\}$.
The time integrals were evaluated using the composite
trapezoidal rule on uniform meshes of $4001$ time points
($8001$ for the weak-coupling ratios). Numerical convergence
was checked by mesh refinement and independent adaptive
quadrature.
The common endpoint numerator is evaluated in a
cancellation-resistant form using the two-component
Bhattacharyya coefficient. The published superfidelity
branches are evaluated through their common
operator weight and the exact qubit norm ratios,
\begin{equation}
 B_{\mathrm s}^{(\HS)}=\sqrt2 B_{\mathrm s}^{(\op)},
 \qquad
 B_{\mathrm s}^{(\trn)}=2 B_{\mathrm s}^{(\op)}.
 \nonumber 
\end{equation}

The numerical implementation was tested on dense grids covering all values of $p$ used in Ref.~\cite{Osan2026},
\begin{equation}
 p\in\{0,0.01,0.10,0.30,0.50,0.70,0.90,1\},
 \nonumber
\end{equation}
and the full coupling intervals shown in the reference figures.  
Within floating-point and quadrature accuracy, the numerical results agree with the general qubit identities and inequalities in Sec.~\ref{sec:qubits}.

\subsection{Full mixed-state Bures branches}

\begin{figure}[t]
 \centering
 \includegraphics[width=\columnwidth]{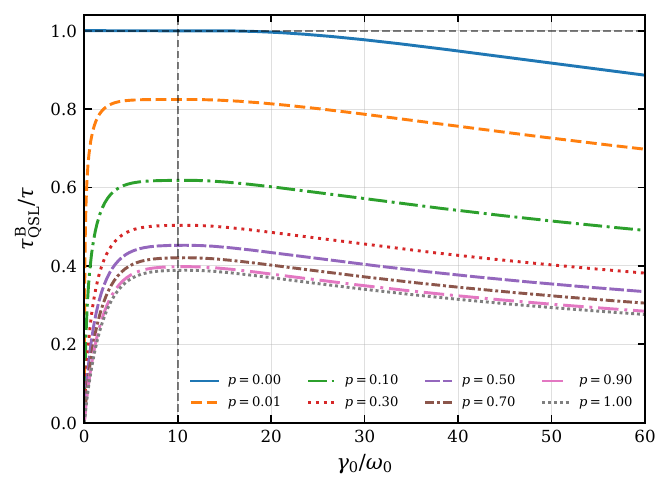}\par\smallskip
 \includegraphics[width=\columnwidth]{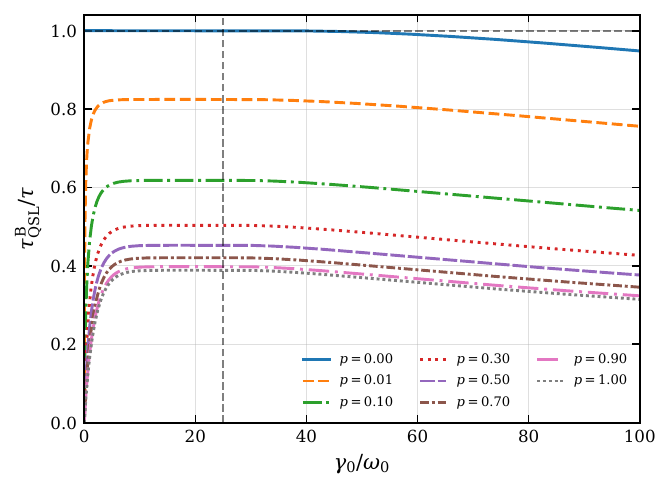}
 \caption{Mixed-initial-state Bures operator-norm QSL in the damped Jaynes--Cummings model as a function of $\gamma_0/\omega_0$, for $\tau=\omega_0=1$. Top panel: $\lambda=20$; bottom panel: $\lambda=50$. The eight initial mixing parameters are shown in both panels. Vertical dashed lines mark $\gamma_0=\lambda/2$. The operator branch coincides with the published superfidelity operator QSL.}
 \label{fig:numBuresOp}
\end{figure}

\begin{figure}[t]
 \centering
 \includegraphics[width=\columnwidth]{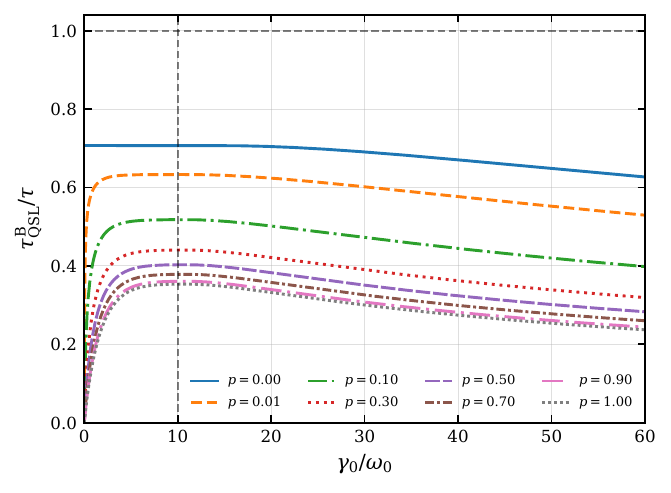}\par\smallskip
 \includegraphics[width=\columnwidth]{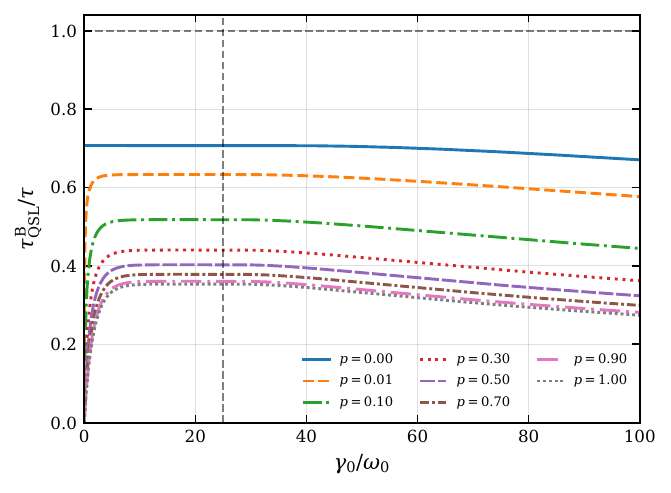}
 \caption{Mixed-initial-state Bures Hilbert--Schmidt QSL for the same parameters as Fig.~\ref{fig:numBuresOp}. Top panel: $\lambda=20$; bottom panel: $\lambda=50$. Vertical dashed lines mark $\gamma_0=\lambda/2$.}
 \label{fig:numBuresHS}
\end{figure}

\begin{figure}[t]
 \centering
 \includegraphics[width=\columnwidth]{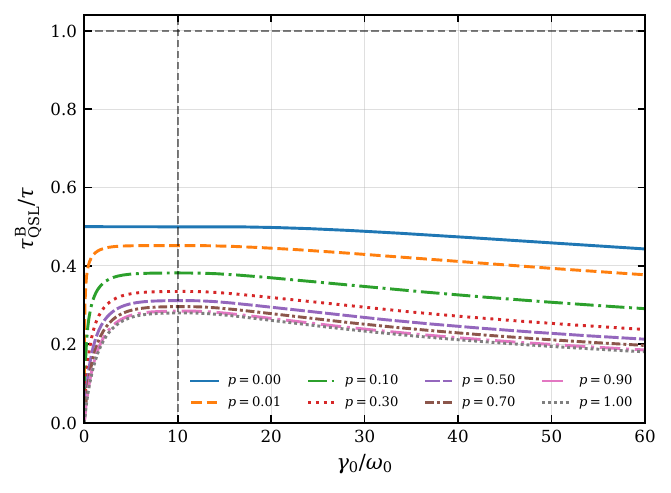}\par\smallskip
 \includegraphics[width=\columnwidth]{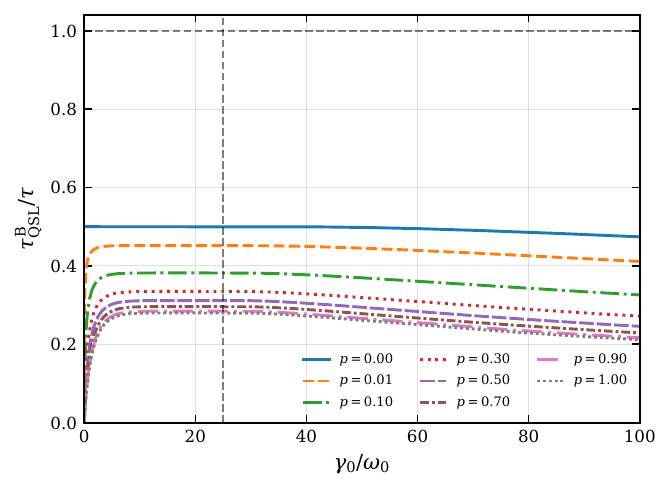}
 \caption{Mixed-initial-state Bures trace-norm QSL for the same parameters as Fig.~\ref{fig:numBuresOp}. Top panel: $\lambda=20$; bottom panel: $\lambda=50$. Vertical dashed lines mark $\gamma_0=\lambda/2$.}
 \label{fig:numBuresTr}
\end{figure}

Figures~\ref{fig:numBuresOp}--\ref{fig:numBuresTr} show the three mixed-state
Bures QSL families for $\lambda=20$ (top panels) and $\lambda=50$ (bottom panels), as
functions of $\gamma_0/\omega_0$. Each figure retains the same eight
initial-state mixing parameters
$p\in\{0,0.01,0.10,0.30,0.50,0.70,0.90,1\}$ used in the reference
superfidelity study \cite{Osan2026}. The operator branch coincides with
the published superfidelity operator QSL, whereas the HS and trace branches
are the distinct mixed-state Bures descendants. For any fixed $p$, the
Bures ordering
$\tau_{\QSL}^{\mathrm B,(\op)}\ge
\tau_{\QSL}^{\mathrm B,(\HS)}\ge
\tau_{\QSL}^{\mathrm B,(\trn)}$
is respected throughout.

The Vertical dashed lines mark the crossover $\gamma_0=\lambda/2$
($\gamma_0/\omega_0=10$ and $25$, respectively).
Beyond this threshold the amplitude can become nonmonotone; whenever
backtracking occurs within the observation interval, it adds to the
weighted total variation in Eq.~\eqref{eq:JCvariation}, potentially
reducing the endpoint-to-path-length QSL ratio.
For $p=0$, the familiar pure-initial-state plateaus are recovered,
whereas any fixed $p>0$ exhibits the weak-coupling coalescence of
all three Bures branches derived in Sec.~\ref{sec:JC}.
At the exactly stationary point $\gamma_0=0$, the QSL expressions
are formally $0/0$; the plotted left-endpoint values are therefore
understood as the continuous one-sided limits $\gamma_0\to0^+$,
not as a separate bound for an unevolving state.
Displaying the Bures families separately is therefore useful even
before any comparison with another fidelity: it reveals the dependence
on the initial mixing and on the reservoir-coupling regime.

\subsection{Direct Bures--superfidelity comparison}

\begin{figure}[t]
 \centering
 \includegraphics[width=\columnwidth]{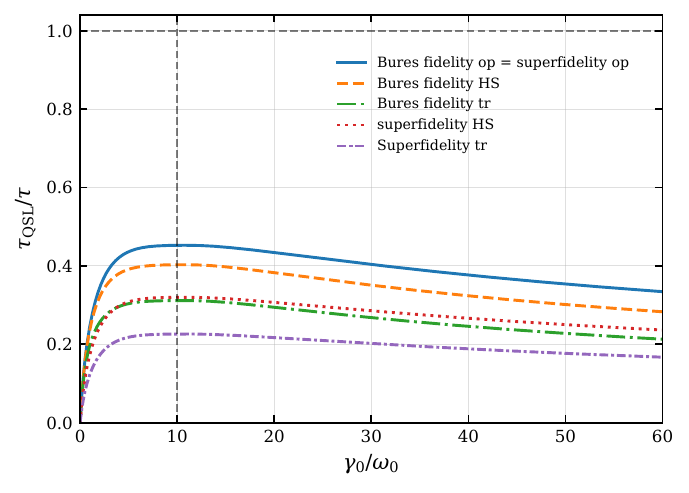}\par\smallskip
 \includegraphics[width=\columnwidth]{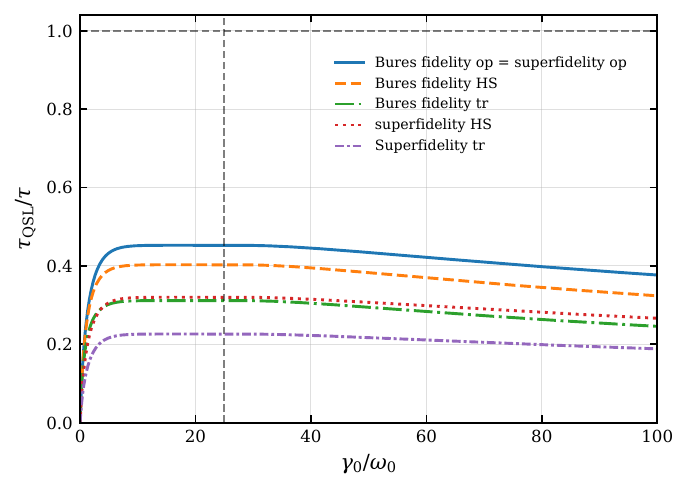}
 \caption{Direct comparison between the mixed-state Bures QSLs and the three published superfidelity QSLs for $p=0.5$ and $\tau=\omega_0=1$. Top panel: $\lambda=20$; bottom panel: $\lambda=50$. The operator branches coincide, and the Bures HS and trace branches lie above their corresponding published superfidelity branches. Vertical dashed lines mark $\gamma_0=\lambda/2$.}
 \label{fig:numCross}
\end{figure}

A representative cross-family comparison is particularly transparent for $p=0.5$. Each panel of Fig.~\ref{fig:numCross} displays five distinct curves because the two operator branches coincide.  At the critical coupling $\gamma_0/\omega_0=10$ for $\lambda=20$, the numerical values are
\begin{align}
 \tau_{\QSL}^{\mathrm B,(\op)}
 &=\tau_{\QSL}^{\mathrm s,(\op)}=0.452529,\nonumber\\
 \tau_{\QSL}^{\mathrm B,(\HS)}&=0.402943,
 &\tau_{\QSL}^{\mathrm s,(\HS)}&=0.319986,\nonumber\\
 \tau_{\QSL}^{\mathrm B,(\trn)}&=0.311546,
 &\tau_{\QSL}^{\mathrm s,(\trn)}&=0.226264.
 \nonumber 
\end{align}
Thus the grouped Bures construction increases the HS and trace QSLs by approximately $25.9\%$ and $37.7\%$, respectively, relative to the published superfidelity branches at this point, while leaving the operator branch (and hence the maximum over the three branches) unchanged.

For $\lambda=50$, the same ordering is preserved.  At the critical value $\gamma_0/\omega_0=25$, the operator QSL is $0.452653$, in numerical agreement with the exact $Q_\tau\to0$ monotone-path limit in Eq.~\eqref{eq:JCplateauQop} for $p=0.5$.   This agrees with the analytical arcsine endpoint expression.

\begin{figure}[t]
 \centering
 \includegraphics[width=\columnwidth]{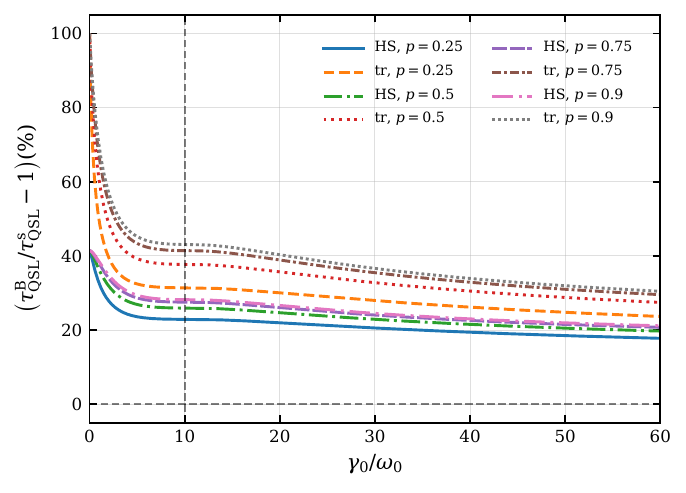}\par\smallskip
 \includegraphics[width=\columnwidth]{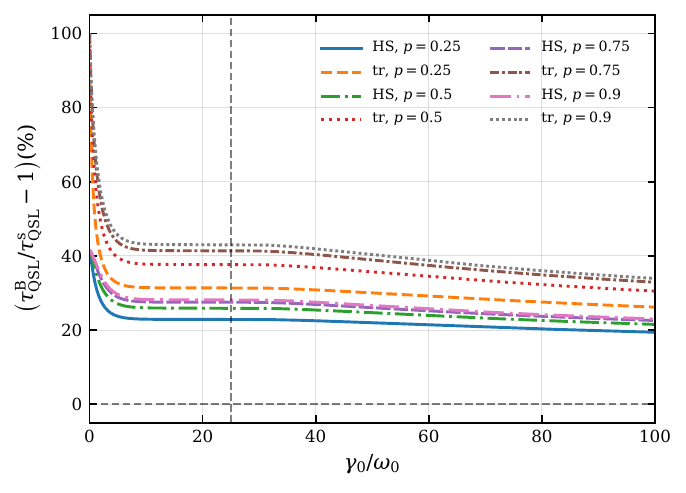}
 \caption{Relative improvement of the Bures HS and trace QSLs over the corresponding published superfidelity bounds, $100[\tau_{\QSL}^{\mathrm B,(q)}/\tau_{\QSL}^{\mathrm s,(q)}-1]$ in percent, for representative mixed initial states. Top panel: $\lambda=20$; bottom panel: $\lambda=50$. Vertical dashed lines mark $\gamma_0=\lambda/2$.}
 \label{fig:numGain}
\end{figure}

To quantify the relative gain obtained with Bures fidelity-based QSL bounds, Fig.~\ref{fig:numGain} displays the percentage improvements $100[\tau_{\QSL}^{\mathrm B,(q)}/\tau_{\QSL}^{\mathrm s,(q)}-1]$, for both $q=\HS$ and $q=\trn$, relative to their published superfidelity counterparts. They remain positive, in agreement with the analytical results. The enhancement is state dependent and varies with the history of the spectral-anisotropy parameter $\chi_t$; it is therefore not reducible to a constant norm factor. The comparable behavior for $\lambda=20$ and $50$ shows that the improvement is tied primarily to the algebraic organization of the fidelity derivative rather than to a special numerical feature of one reservoir width.

\subsection{Weak-coupling coalescence versus fixed superfidelity ratios}

\begin{figure}[t]
 \centering
 \includegraphics[width=\columnwidth]{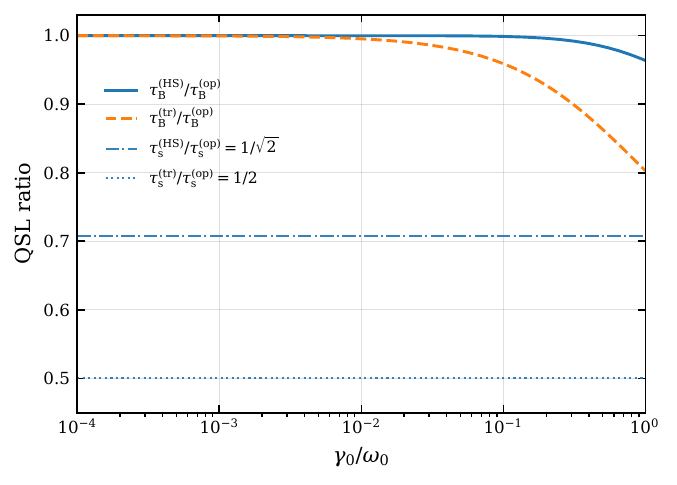}
 \caption{Weak-coupling QSL ratios for $p=0.5$ and $\lambda=20$.  The two Bures ratios tend to one as $\gamma_0\to0^+$, whereas the published superfidelity ratios are the fixed values $1/\sqrt2$ and $1/2$.}
 \label{fig:numWeakRatios}
\end{figure}

The most distinctive numerical signature of the mixed-state Bures construction occurs at very weak coupling.  For every fixed $p>0$, Sec.~\ref{sec:JC} predicts
\begin{equation}
 \frac{\tau_{\QSL}^{\mathrm B,(\HS)}}{\tau_{\QSL}^{\mathrm B,(\op)}}\to1,
 \qquad
 \frac{\tau_{\QSL}^{\mathrm B,(\trn)}}{\tau_{\QSL}^{\mathrm B,(\op)}}\to1
 \quad(\gamma_0\to0^+),
 \nonumber 
\end{equation}
whereas the published superfidelity ratios remain exactly
\begin{equation}
 \frac{\tau_{\QSL}^{\mathrm s,(\HS)}}{\tau_{\QSL}^{\mathrm s,(\op)}}=\frac1{\sqrt2},
 \qquad
 \frac{\tau_{\QSL}^{\mathrm s,(\trn)}}{\tau_{\QSL}^{\mathrm s,(\op)}}=\frac12.
 \nonumber 
\end{equation}
Figure~\ref{fig:numWeakRatios} makes this contrast explicit.  For $p=0.5$, both Bures ratios approach unity over several decades in $\gamma_0$, while the superfidelity ratios remain fixed at their norm-determined values.  This is precisely the numerical manifestation of $\Omega_t=\id+O(\gamma_0)$ for an interior initial state.

This limiting behavior is nonuniform in $p$.  At $p=0$ the initial state changes rank, $\Omega_t$ reduces to the pure-state projector, and the Bures ratios are instead $1/\sqrt2$ and $1/2$ throughout the monotone pure-state sector.  The numerical curves therefore confirm rather than remove the distinction between a fixed strictly mixed initial state followed by $\gamma_0\to0^+$ and the separate pure-state limit $p\to0$.

\section{Noncommuting mixed-qubits: Markovian pure dephasing}
\label{subsec:noncommutingQubit}

\begin{figure}[t]
 \centering
 \includegraphics[width=\columnwidth]{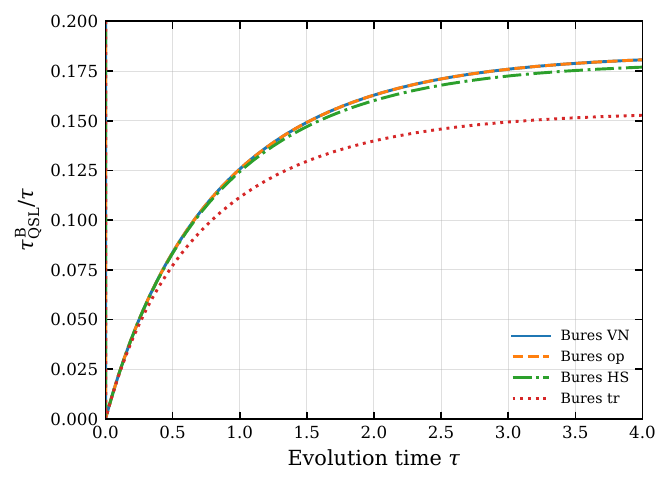}
 \caption{Normalized Bures QSL ratios $\tau_{\QSL}/\tau$ for the noncommuting mixed-qubit dephasing trajectory of Eqs.~\eqref{eq:dephasingRho0}--\eqref{eq:dephasingBloch}. The Bures VN and operator branches coincide even though $[\rho_0,\rho_t]\neq0$; the Bures Hilbert--Schmidt and trace branches lie below them.}
 \label{fig:qubitDephasingNoncommuting}
\end{figure}

The preceding identities were derived for arbitrary qubit trajectories, but  the Jaynes--Cummings family studied above is diagonal in a fixed basis.  To make clear that the exact qubit coincidence is not a commuting-state artifact, consider instead the full-rank initial state
\begin{equation}
 \rho_0=\frac12\left(\id+0.60\,\sigma_x+0.30\,\sigma_z\right)
 \label{eq:dephasingRho0}
\end{equation}
under the pure-dephasing semigroup
\begin{equation}
 \dot\rho_t=\frac{\kappa}{2}(\sigma_z\rho_t\sigma_z-\rho_t),
 \qquad \kappa=1.
 \label{eq:dephasingGenerator}
\end{equation}
Its Bloch vector is
\begin{equation}
 \bm r_t=(0.60e^{-t},0,0.30),
 \label{eq:dephasingBloch}
\end{equation}
so $\rho_0$ and $\rho_t$ do not commute for $t>0$; explicitly,
\begin{equation}
 \norm{[\rho_0,\rho_t]}{\HS}
 =\frac{0.60\times0.30}{\sqrt2}(1-e^{-t})>0.
 \nonumber 
\end{equation}
Nevertheless, the tangent is a Hermitian traceless qubit operator and therefore retains the twofold singular-value degeneracy. Figure~\ref{fig:qubitDephasingNoncommuting} displays the three distinct Bures curves: the coincident direct VN and operator branches, the Hilbert--Schmidt branch, and the trace branch. Their ordering is the one established for all regular qubit trajectories. The figure shows the dimensionless ratios $\tau_{\QSL}/\tau$ as the evolution interval increases; no superfidelity curve is included.

\bigskip
\section{Concluding remarks}
\label{sec:conclusions}

We have extended the fidelity-rate construction based on the exact Bures-fidelity to arbitrary finite-dimensional mixed initial states. The resulting state-dependent positive operator $\Omega_t$, defined in Eq.~\eqref{eq:OmegaDef}, provides an exact representation of the fidelity time-rate, $\dot\FB(t)=\Tr(\Omega_t\dot\rho_t)$. It reduces to the initial-state projector in the pure-reference case. Thus, the extension retains the same distinguishability functional to derive the bounds to the QSLs rather than replacing it by an alternative fidelity.

Applying von Neumann's trace inequality to this derivative produces a singular-value-resolved Bures QSL before any further norm simplification. Its operator-, Hilbert--Schmidt-, and trace-generator descendants arise from Schatten relaxations; accordingly,
\begin{equation}
 \tau_{\QSL}^{\mathrm B,(\mathrm{VN})}
 \geq \max\!\left\{
 \tau_{\QSL}^{\mathrm B,(\op)},
 \tau_{\QSL}^{\mathrm B,(\HS)},
 \tau_{\QSL}^{\mathrm B,(\trn)}\right\}.
 \nonumber 
\end{equation}
For $d>2$ the three descendants have no universal total ordering, although the Hilbert--Schmidt QSL obeys the geometric-mean constraint of Eq.~\eqref{eq:geometricQSL}. The qutrit cascade illustrates both the strict advantage of the von Neumann spectral parent over all three norm-relaxed bounds and the changing order of the latter. 

Qubits exhibit a stronger ordering because every Hermitian traceless $2\times2$ tangent has two equal singular values:
\begin{equation}
 \tau_{\QSL}^{\mathrm B,(\mathrm{VN})}
 =\tau_{\QSL}^{\mathrm B,(\op)}
 \geq\tau_{\QSL}^{\mathrm B,(\HS)}
 \geq\tau_{\QSL}^{\mathrm B,(\trn)}.
 \nonumber
\end{equation}
Moreover, the identity $\FB=\Fs$ for qubits gives the exact equality
\begin{equation}
 \tau_{\QSL}^{\mathrm B,(\mathrm{VN})}
 =\tau_{\QSL}^{\mathrm B,(\op)}
 =\tau_{\QSL}^{\mathrm s,(\op)},
 \qquad (d=2),
 \nonumber
\end{equation}
where the last expression is the superfidelity operator-norm branch presented in Refs.~\cite{WuYu2020,Osan2026}. The Bures Hilbert--Schmidt and trace QSLs are at least as strong as the corresponding superfidelity branches shown in Refs.~\cite{WuYu2020,Osan2026}.

More generally, as shown in Appendix~\ref{app:schatten-general}, the three norm-based bounds can be embedded in a continuous family associated with conjugate Schatten exponents. The resulting QSL is log-concave in the reciprocal exponent
$1/\alpha$ and is maximized by the operator-norm branch for
qubits, whereas intermediate exponents may yield tighter
bounds than both endpoint branches in higher dimensions.

Beyond providing lower bounds on the evolution time, the mixed-state Bures-fidelity construction also offers a useful characterization of the dynamical behavior of the system. In the damped Jaynes--Cummings model, the weak-coupling growth, the approximately constant Markovian plateaus, and the changes associated with non-Markovian population revivals can all be understood from the analytical expressions derived for the Bures QSLs. In particular, their representation in terms of weighted total variations of the dynamical amplitude provides a direct connection between the behavior of the bounds and the history of the evolution. As shown in Figs.~\ref{fig:numBuresOp},~\ref{fig:numBuresHS} and~\ref{fig:numBuresTr}, for each fixed strictly mixed initial state all three branches initially grow linearly and coalesce to leading order as $\gamma_0\to0^+$. At intermediate couplings, the approximately constant plateau depends on the initial mixing and can be understood from the monotone-path endpoint expressions of Sec.~\ref{subsec:JCMarkov}. When population revivals occur within the observation interval, the additional weighted path variation can reduce the QSLs. The shift of these dynamical features with the reservoir width $\lambda$ is also described by the analytical results of Sec.~\ref{sec:JC}.

An important consistency result concerns the initially excited pure state $\rho_0=|1\rangle\langle1|$ ($p=0$). Whenever the excited-state population decays monotonically, in particular throughout the Markovian regime of the model, the Bures operator-norm QSL is tight: $\tau_{\QSL}^{\mathrm B,(\op)}=\tau$. The corresponding Hilbert--Schmidt and trace branches give $\tau/\sqrt2$ and $\tau/2$, respectively. Thus the mixed-state extension exactly recovers the known pure-state bounds, while the loss of tightness induced by nonmonotone trajectories is consistent with the weighted-path interpretation. The pure-state plateau must be distinguished from the weak-coupling behavior at any fixed $p>0$, for which the three Bures bounds approach one another but vanish linearly with $\gamma_0$.

The relative-gain curves in Fig.~\ref{fig:numGain} quantify the improvement of the Bures Hilbert--Schmidt and trace QSLs over their corresponding published superfidelity bounds for mixed initial qubit states. At $p=0.5$, $\lambda=20$, and $\gamma_0/\omega_0=10$, the gains are approximately $25.9\%$ and $37.7\%$, respectively; for fixed $p>0$ and $\gamma_0\to0^+$, the ratios of the corresponding QSLs approach $\sqrt2$ and $2$. At finite coupling, the gain depends on both the initial mixing and the dynamics, reflecting the spectral information retained by the grouped Bures fidelity-rate operator. As a result, the Bures fidelity HS and trace branches can improve on their published superfidelity counterparts without changing the strongest (operator-norm) bound~\cite{WuYu2020,Osan2026}. A noncommuting dephasing trajectory independently confirms that the Bures von Neumann/operator coincidence does not rely on diagonal dynamics.

Finally, fidelity backtracking can reduce an endpoint-based QSL even before any operator inequality is introduced. Therefore, the exact fidelity variation, the von Neumann spectral estimate, and the subsequent Schatten reductions identify distinct sources of looseness. In particular, the qutrit cascade provides an example in which the fidelity decreases monotonically, allowing the loss of tightness to be attributed entirely to the operator inequalities used in the construction. Keeping these steps separate permits a consistent interpretation of the dimension-dependent hierarchy and of the dynamical behavior displayed in the figures. 

\bigskip
\section*{Acknowledgments}
N.M.I. holds a fellowship from the National Research Council of Argentina (CONICET). A.P.M and T.M.O are researchers at CONICET. 
The authors acknowledge financial support from CONICET
(Grants PIP 135/23 and PIP 11220210100963CO) and from
the Secretar\'ia de Ciencia y T\'ecnica de la Universidad Nacional de C\'ordoba (SeCyT-UNC, Argentina, Proyecto
Consolidar 2023--2025).

\section*{Data availability}

The numerical data presented in the figures were generated by evaluating the analytical expressions derived in this article. All the information necessary to reproduce the results, including the analytical expressions and numerical calculations, is provided in the article. No external datasets were used.

\appendix

\section{Derivative of the trace square root and rank-deficient states}
\label{app:rank}

The only delicate analytic point in the mixed-state Bures derivation is the square-root derivative at the boundary of the positive cone.  Let $X(t)\ge0$ be a differentiable finite-dimensional matrix path.  If $X(t)>0$ on an open interval, the spectral trace function
\begin{equation}
 \Phi[X]=\Tr f(X),
 \qquad
 f(x)=\sqrt x,
 \nonumber
\end{equation}
is Fr\'echet differentiable and
\begin{equation}
 \frac{\dd}{\dd t}\Tr\sqrt{X_t}
 =\frac12\Tr(X_t^{-1/2}\dot X_t).
 \nonumber 
\end{equation}
This trace identity does not require $X_t$ and $\dot X_t$ to commute.

Suppose next that $X_t$ is singular but has locally constant rank.  Write its spectral resolution as
\begin{equation}
 X_t=\sum_{k=1}^{r}x_k(t)|k_t\rangle\langle k_t|,
 \qquad x_k(t)>0,
 \nonumber
\end{equation}
and define the support inverse square root
\begin{equation}
 X_{t,\supp}^{-1/2}
 \doteq\sum_{k=1}^{r}\frac{1}{\sqrt{x_k(t)}}
 |k_t\rangle\langle k_t|.
 \nonumber 
\end{equation}
The zero eigenvalues remain zero while the rank is locally constant.  Differentiating the positive eigenvalues and using the fact that off-diagonal eigenvector terms do not contribute to the trace gives
\begin{equation}
 \frac{\dd}{\dd t}\Tr\sqrt{X_t}
 =\frac12\Tr\left(X_{t,\supp}^{-1/2}\dot X_t\right).
 \nonumber 
\end{equation}
Thus a fixed support subspace is not required; local constancy of the rank is sufficient.  Equation~\eqref{eq:OmegaDef} is to be interpreted with $X_{t,\supp}^{-1/2}$ whenever $X_t$ is singular.

If $X_t=0$ on an open interval, then $F_{\mathrm B}(t)=0$ there and its derivative vanishes; one may take $\Omega_t=0$ as a convenient derivative representative on that interval.  This convention is separate from an isolated rank-zero point, where one must use the appropriate one-sided or almost-everywhere formulation.

At a rank-changing time, the scalar derivative of $\sqrt{x}$ at $x=0$ can be singular.  This does not automatically invalidate the integrated QSL.  A sufficient formulation for the main results is the following: $F_{\mathrm B}(t)$ is absolutely continuous on $[0,\tau]$; Eq.~\eqref{eq:FdotOmega} holds for almost every $t$ (for example, on the union of constant-rank intervals); and the chosen instantaneous majorant is integrable.  The fundamental theorem for absolutely continuous functions then gives
\begin{equation}
 F_{\mathrm B}(\tau)-F_{\mathrm B}(0)
 =\int_0^\tau \dot F_{\mathrm B}(t)\,\dd t,
 \nonumber
\end{equation}
so isolated rank-changing points do not contribute separately.   If a norm of $\Omega_t$ diverges near such a point, one must verify the integrability of the chosen instantaneous majorant, including its tangent factor.  This is the precise regularity qualification attached to the phrase ``arbitrary mixed initial state'' in the main text.

At $t=0$ the support-inverse expression has an especially simple form.  If
$\rho_0=\sum_{j=1}^{r}p_j|j\rangle\langle j|$ with $p_j>0$, then $X_0=\rho_0^2$, $g_0=1$, and
\begin{equation}
 \Omega_0
 =\sum_{j=1}^{r}|j\rangle\langle j|
 =\Pi_0,
 \nonumber 
\end{equation}
 which gives the support projector of the initial state.  The pure-state case corresponds to $r=1$.  A genuinely mixed qubit is automatically full rank ($r=2$), although $\rho_t$ can approach the boundary of the Bloch ball during a nonunitary evolution.

\section{Qubit identities used in the comparison}
\label{app:qubitidentities}

For a qubit density matrix with eigenvalues $\lambda$ and $1-\lambda$,
\begin{equation}
 \Tr\rho^2=\lambda^2+(1-\lambda)^2
 =1-2\lambda(1-\lambda),
 \nonumber
\end{equation}
so
\begin{equation}
 1-\Tr\rho^2=2\det\rho.
 \nonumber
\end{equation}
Also, the Cayley--Hamilton identity for a $2\times2$ matrix with unit trace is
\begin{equation}
 \rho^2-\rho+(\det\rho)\id=0,
 \nonumber
\end{equation}
which implies
\begin{equation}
 \operatorname{adj}(\rho)=\id-\rho.
 \nonumber
\end{equation}
These two identities are part of the algebraic reason why the general mixed-state Bures derivative simplifies so strongly in dimension two.  A direct identity for a positive definite $2\times2$ matrix,
\begin{equation}
 \sqrt X=\frac{X+\sqrt{\det X}\,\id}{\sqrt{\Tr X+2\sqrt{\det X}}},
 \nonumber
\end{equation}
is the additional equation needed to prove the exact matrix equality \eqref{eq:OmegaQubit}; equality of differentials on the trace-one manifold alone would determine the derivative representative only modulo the identity.

For the Bloch representation $\rho=(\id+\bm r\cdot\bm\sigma)/2$,
\begin{equation}
 \Tr\rho^2=\frac{1+|\bm r|^2}{2},
 \qquad
 \det\rho=\frac{1-|\bm r|^2}{4}.
 \nonumber
\end{equation}
The qubit tangent $\dot\rho=(\dot{\bm r}\cdot\bm\sigma)/2$ has eigenvalues $\pm|\dot{\bm r}|/2$, giving Eq.~\eqref{eq:qubittangentnorms}.

\section{Ordering and interpolation of Schatten-norm QSL bounds}
\label{app:schatten-general}

The three norm-relaxed bounds derived in Sec.~\ref{sec:buresmixed} can be
regarded as particular members of a continuous family of
Bures-fidelity bounds associated with conjugate Schatten
exponents. We use $\alpha$ and $\beta$ to denote these
exponents, with
\begin{equation}
 \frac{1}{\alpha}+\frac{1}{\beta}=1,
 \qquad 1\leq\alpha,\beta\leq\infty.
 \nonumber 
\end{equation}
For an operator $A$ with singular values $s_i$, the
Schatten norm is defined as
\begin{equation}
 \|A\|_\alpha=
 \left(\sum_i s_i^\alpha\right)^{1/\alpha},
 \qquad
 \|A\|_\infty=\max_i s_i\equiv\norm{A}{\op}.
 \nonumber 
\end{equation}

Starting from the direct von Neumann spectral rate bound
and applying H\"older's inequality~\cite{Watrous2018}
to the nonnegative singular-value sequences
$\omega_i(t)$ and $\lambda_i(t)$, we obtain
\begin{align}
 |\dot F_B(t)|
 &\leq b_B^{(\mathrm{VN})}(t)
 =\sum_i\omega_i(t)\lambda_i(t)
 \nonumber\\
 &\leq \|\Omega_t\|_\beta\|\dot\rho_t\|_\alpha.
 \label{eq:appSchattenHolder}
\end{align}
Define the corresponding instantaneous bound and its time
average by
\begin{align}
 b_B^{(\alpha)}(t)
 &=\|\Omega_t\|_\beta\|\dot\rho_t\|_\alpha,
 \nonumber\\ 
 B_B^{(\alpha)}(\tau)
 &=\frac{1}{\tau}\int_0^\tau b_B^{(\alpha)}(t)\,dt.
 \nonumber 
\end{align}
The fidelity-rate construction then yields the family
\begin{equation}
 \tau_{\mathrm{QSL}}^{B,(\alpha)}
 =\frac{1-F_B(\tau)}{B_B^{(\alpha)}(\tau)}.
 \label{eq:appSchattenQSL}
\end{equation}
The choices $\alpha=1,2,\infty$ recover the trace-,
Hilbert--Schmidt-, and operator-norm branches, respectively.
Under the regularity and finiteness assumptions of
Sec.~\ref{sec:buresmixed} and for $1-F_B(\tau)>0$,
Eq.~\eqref{eq:appSchattenHolder} implies
\begin{equation}
 \tau\geq\tau_{\mathrm{QSL}}^{B,(\mathrm{VN})}
 \geq \tau_{\mathrm{QSL}}^{B,(\alpha)}
 \qquad (1\leq\alpha\leq\infty).
 \nonumber 
\end{equation}
Thus, the direct von Neumann bound is the spectral parent
of the whole Schatten family.

\subsection{Interpolation relations}

Let $\alpha_1$ and $\alpha_2$ be two Schatten exponents,
with conjugate exponents $\beta_1$ and $\beta_2$.
For $0\leq\theta\leq1$, define
\begin{align}
 \frac{1}{\alpha_\theta}
 &=\frac{1-\theta}{\alpha_1}
   +\frac{\theta}{\alpha_2},
 \nonumber\\
 \frac{1}{\beta_\theta}
 &=\frac{1-\theta}{\beta_1}
   +\frac{\theta}{\beta_2}.
 \nonumber 
\end{align}
The two interpolated exponents are also conjugate.
The Schatten interpolation inequality
\begin{equation}
 \|A\|_{\alpha_\theta}
 \leq
 \|A\|_{\alpha_1}^{1-\theta}
 \|A\|_{\alpha_2}^{\theta}
 \label{eq:appSchattenInterpolation}
\end{equation}
follows from H\"older's inequality applied to the
singular values, with infinite exponents included by
continuity. Indeed, for finite exponents,
\begin{align}
 \sum_i s_i^{\alpha_\theta}
 &=
 \sum_i (s_i^{\alpha_1})^{
 (1-\theta)\alpha_\theta/\alpha_1}
 (s_i^{\alpha_2})^{
 \theta\alpha_\theta/\alpha_2}
 \nonumber\\
 &\leq
 \left(\sum_i s_i^{\alpha_1}\right)^{
 (1-\theta)\alpha_\theta/\alpha_1}
 \left(\sum_i s_i^{\alpha_2}\right)^{
 \theta\alpha_\theta/\alpha_2}.
 \nonumber 
\end{align}
Taking the $\alpha_\theta$th root yields
Eq.~\eqref{eq:appSchattenInterpolation}.

Applying the interpolation inequality separately to
$\dot\rho_t$ and $\Omega_t$, with their respective
exponents, gives
\begin{equation}
 b_B^{(\alpha_\theta)}(t)
 \leq
 [b_B^{(\alpha_1)}(t)]^{1-\theta}
 [b_B^{(\alpha_2)}(t)]^\theta.
 \nonumber 
\end{equation}
A further application of H\"older's inequality, now
to the time integral, yields
\begin{equation}
 B_B^{(\alpha_\theta)}(\tau)
 \leq
 [B_B^{(\alpha_1)}(\tau)]^{1-\theta}
 [B_B^{(\alpha_2)}(\tau)]^\theta.
 \nonumber 
\end{equation}
Since the numerator in Eq.~\eqref{eq:appSchattenQSL}
is common to the whole family and is assumed positive,
we arrive at
\begin{equation}
 \tau_{\mathrm{QSL}}^{B,(\alpha_\theta)}
 \geq
 \left(\tau_{\mathrm{QSL}}^{B,(\alpha_1)}\right)^{1-\theta}
 \left(\tau_{\mathrm{QSL}}^{B,(\alpha_2)}\right)^\theta.
 \nonumber 
\end{equation}
Hence, the QSL is log-concave as a function of the
reciprocal exponent $1/\alpha$. In particular, setting
$\alpha_1=1$ and $\alpha_2=\infty$ gives
\begin{equation}
 \tau_{\mathrm{QSL}}^{B,(\alpha)}
 \geq
 \left(\tau_{\mathrm{QSL}}^{B,(\mathrm{tr})}\right)^{1/\alpha}
 \left(\tau_{\mathrm{QSL}}^{B,(\mathrm{op})}\right)^{1-1/\alpha}.
 \nonumber 
\end{equation}
For $\alpha=2$, this reduces to the geometric-mean
constraint for the Hilbert--Schmidt branch established
in Sec.~\ref{sec:buresmixed}.

\subsection{Absence of universal monotonicity in higher dimensions}

The interpolation relation does not imply a monotonic
ordering of the QSLs as $\alpha$ varies. This can be seen
by extending the initial-time diagnostic of Sec.~\ref{sec:buresmixed}.
For a full-rank initial state and a tangent with singular
values $(1,1,0,\ldots)$, we have $\Omega_0=I_d$ and
\begin{equation}
 b_B^{(\alpha)}(0)
 =d^{1/\beta}2^{1/\alpha}
 =d\left(\frac{2}{d}\right)^{1/\alpha}.
 \nonumber 
\end{equation}
For $d>2$, this expression is strictly increasing with
$\alpha$. In contrast, for a pure reference state,
$\Omega_t=\rho_0$ and, for the same tangent singular
values,
\begin{equation}
 b_B^{(\alpha)}(t)=2^{1/\alpha},
 \nonumber 
\end{equation}
which is strictly decreasing with $\alpha$.
Both behaviors can be realized over sufficiently short
time intervals by the density-operator path
$\rho_t=\rho_0+tD$, with
$D=\mathrm{diag}(-1,1,0,\ldots)$ in units of a fixed rate
and initial states $I_d/d$ and
$\mathrm{diag}(1,0,\ldots)$, respectively. The strict initial-time
ordering for any two distinct exponents persists for
sufficiently small positive $\tau$ by continuity in the
full-rank case, and the endpoint fidelity displacement is
positive for both paths. Thus, no monotonic ordering of the
integrated bounds holds universally for $d>2$.

Moreover, an intermediate exponent may yield a tighter
bound than both endpoint branches. As a simple example,
consider a rank-two qutrit initial state and a diagonal
trajectory,
\begin{align}
 \rho_0&=\mathrm{diag}(1/2,1/2,0),
 \nonumber\\
 \rho_t&=\rho_0+t\,\mathrm{diag}(-1,3/4,1/4),
 \quad 0\leq t<1/2,
 \nonumber 
\end{align}
in the same rate units. Here $\Omega_0=\mathrm{diag}(1,1,0)$,
and the tangent singular values are $(1,3/4,1/4)$.
Consequently,
\begin{equation}
 b_B^{(1)}(0)=b_B^{(\infty)}(0)=2,
 \qquad b_B^{(2)}(0)=\frac{\sqrt{13}}{2}<2.
 \nonumber 
\end{equation}
The support of $X_t$ is constant on this interval, so the
strict inequalities persist for sufficiently small
positive $\tau$. Since $\dot F_B(0)=-1/4$, the endpoint
displacement is positive there, and therefore
\begin{equation}
 \tau_{\mathrm{QSL}}^{B,(2)}
 >
 \max\left\{
 \tau_{\mathrm{QSL}}^{B,(1)},
 \tau_{\mathrm{QSL}}^{B,(\infty)}
 \right\}.
 \nonumber 
\end{equation}
This illustrates why the optimal Schatten exponent
cannot, in general, be selected independently of the
initial state and the dynamics.

\subsection{Complete ordering for qubits}

For a qubit, the two singular values of every Hermitian
traceless tangent are equal to
$v_t=\|\dot\rho_t\|_{\mathrm{op}}$, as shown in Sec.~\ref{sec:qubits}.
Hence
\begin{equation}
 \|\dot\rho_t\|_\alpha=2^{1/\alpha}v_t.
 \nonumber 
\end{equation}
Using the eigenvalues $\omega_+(t)$ and $\omega_-(t)$ of
the positive sensitivity operator $\Omega_t$, we obtain
\begin{equation}
 b_B^{(\alpha)}(t)
 =2v_t\left(
 \frac{\omega_+^\beta(t)+\omega_-^\beta(t)}{2}
 \right)^{1/\beta}.
 \label{eq:appSchattenQubitMean}
\end{equation}
At $\beta=\infty$, the factor in parentheses with its
exponent is understood as the largest eigenvalue.
The generalized mean in Eq.~\eqref{eq:appSchattenQubitMean}
is nondecreasing with $\beta$. Since $\beta$ is
nonincreasing with $\alpha$, it follows that
\begin{equation}
 b_B^{(\alpha_2)}(t)\leq b_B^{(\alpha_1)}(t),
 \qquad 1\leq\alpha_1\leq\alpha_2\leq\infty.
 \nonumber 
\end{equation}
The time-integrated bounds consequently satisfy
\begin{equation}
 \tau_{\mathrm{QSL}}^{B,(\alpha_2)}
 \geq\tau_{\mathrm{QSL}}^{B,(\alpha_1)}.
 \nonumber 
\end{equation}
Furthermore, for $\alpha=\infty$ ($\beta=1$),
\begin{align}
 b_B^{(\infty)}(t)
 &=v_t[\omega_+(t)+\omega_-(t)]
 \nonumber\\
 &=b_B^{(\mathrm{VN})}(t).
 \nonumber 
\end{align}

Therefore, the operator-norm bound is the strongest
member of the entire Schatten family for regular qubit
trajectories and coincides with the direct von Neumann
bound. Thus, the ordering of the three norm-relaxed branches
derived in Sec.~\ref{sec:qubits} is a particular case of the
continuous hierarchy established here.


\vfill


\begin{thebibliography}{99}

\bibitem{Mandelstam1945}
L.~Mandelstam and I.~Tamm,
The uncertainty relation between energy and time in non-relativistic quantum mechanics,
J. Phys. (USSR) \textbf{9}, 249 (1945).

\bibitem{Fleming1973} G. N. Fleming,
A unitarity bound on the evolution of nonstationary states,
Nuovo Cimento A \textbf{16}, 232 (1973).

\bibitem{Bhatta1983} K. Bhattacharyya,
Quantum decay and the Mandelstam–Tamm energy inequality,
J. Phys. A \textbf{16}, 2993 (1983).

\bibitem{Anandan1990}
J.~Anandan and Y.~Aharonov,
Geometry of quantum evolution,
Phys. Rev. Lett. \textbf{65}, 1697 (1990).

\bibitem{Vaidman1991} L. Vaidman,
Minimum time for the evolution to an orthogonal quantum state,
Am. J. Phys. \textbf{60}, 182 (1991).

\bibitem{Uffink1993} J. Uffink,
The rate of evolution of a quantum state,
Am. J. Phys. \textbf{61}, 935 (1993).

\bibitem{Pfeifer1993} P. Pfeifer,
How fast can a quantum state change with time?,
Phys. Rev. Lett. \textbf{70}, 3365 (1993).

\bibitem{Margolus1998}
N.~Margolus and L.~B. Levitin,
The maximum speed of dynamical evolution,
Physica D \textbf{120}, 188 (1998).

\bibitem{Brody2003} D. C. Brody,
Elementary derivation for passage times,
J. Phys. A \textbf{36}, 5587 (2003).

\bibitem{Giovannetti2003} V. Giovannetti, S. Lloyd, and L. Maccone,
Quantum limits to dynamical evolution,
Phys. Rev. A \textbf{67}, 052109 (2003).

\bibitem{Luo2004} S. Luo,
How fast can a quantum state evolve into a target state?,
Physica D \textbf{189}, 1 (2004).

\bibitem{Levitin2009} L. B. Levitin and T. Toffoli,
Fundamental limit on the rate of quantum dynamics: The unified bound is tight,
Phys. Rev. Lett. \textbf{103}, 160502 (2009).

\bibitem{Jones2010} P. J. Jones and P. Kok,
Geometric derivation of the quantum speed limit,
Phys. Rev. A \textbf{82}, 022107 (2010).

\bibitem{Zwierz2012} M. Zwierz,
Comment on ``Geometric derivation of the quantum speed limit'',
Phys. Rev. A \textbf{86}, 016101 (2012).

\bibitem{DeffnerLutz2013}
S.~Deffner and E.~Lutz,
Quantum speed limit for non-Markovian dynamics,
Phys. Rev. Lett. \textbf{111}, 010402 (2013).

\bibitem{delCampo2013}
A.~del Campo, I.~L. Egusquiza, M.~B. Plenio, and S.~F. Huelga,
Quantum speed limits in open system dynamics,
Phys. Rev. Lett. \textbf{110}, 050403 (2013).

\bibitem{Taddei2013}
M.~M. Taddei, B.~M. Escher, L.~Davidovich, and R.~L. de Matos Filho,
Quantum speed limit for physical processes,
Phys. Rev. Lett. \textbf{110}, 050402 (2013).

\bibitem{Morley-Short2014} S. Morley-Short, L. Rosenfeld, and P. Kok,
Unitary evolution and the distinguishability of quantum states,
Phys. Rev. A \textbf{90}, 062116 (2014).

\bibitem{Pires2016}
D.~P. Pires, M.~Cianciaruso, L.~C. C\'eleri, G.~Adesso, and D.~O. Soares-Pinto,
Generalized geometric quantum speed limits,
Phys. Rev. X \textbf{6}, 021031 (2016).

\bibitem{Frey2016}
M.~R.~Frey,
Quantum speed limits---primer, perspectives, and
potential future directions,
Quantum Inf. Process.\textbf{15}, 3919--3950 (2016).

\bibitem{Mirkin2016} N. Mirkin, F. Toscano, and D. A. Wisniacki,
Quantum-speed-limit bounds in an open quantum evolution,
Phys. Rev. A \textbf{94}, 052125 (2016).

\bibitem{DeffnerCampbell2017}
S.~Deffner and S.~Campbell,
Quantum speed limits: from Heisenberg's uncertainty
principle to optimal quantum control, J. Phys. A: Math. Theor.\textbf{50}, 453001 (2017).


\bibitem{Campaioli2018}
F.~Campaioli, F.~A. Pollock, F.~C. Binder, and K.~Modi,
Tightening quantum speed limits for almost all states,
Phys. Rev. Lett. \textbf{120}, 060409 (2018).

\bibitem{Funo2019}
K.~Funo, N.~Shiraishi, and K.~Saito,
Speed limit for open quantum systems,
New J. Phys. \textbf{21}, 013006 (2019).

\bibitem{OConnor2021}
E.~O'Connor, G.~Guarnieri, and S.~Campbell,
Action quantum speed limits,
Phys. Rev. A \textbf{103}, 022210 (2021).

\bibitem{Lan2022}
K.~Lan, S.~Xie, and X.~Cai,
Geometric quantum speed limits for Markovian dynamics
in open quantum systems,
New J. Phys. \textbf{24}, 055003 (2022).

\bibitem{Hornedal2022}
N.~H\"ornedal, D.~Allan, and O.~S\"onnerborn,
Extensions of the Mandelstam--Tamm quantum speed limit to systems in mixed states,
New J. Phys. \textbf{24}, 055004 (2022).

\bibitem{HornedalSonnerborn2023}
N.~H\"ornedal and O.~S\"onnerborn,
Margolus--Levitin quantum speed limit for an arbitrary fidelity,
Phys. Rev. Research \textbf{5}, 043234 (2023).

\bibitem{Bagchi2023}
S.~Bagchi, D.~Thakuria, and A.~K. Pati,
Stronger quantum speed limit for mixed quantum states,
Entropy \textbf{25}, 1046 (2023).

\bibitem{Mai2023} Z.-y. Mai and C.-s. Yu,
Tight and attainable quantum speed limit for open systems,
Phys. Rev. A \textbf{108}, 052207 (2023).

\bibitem{Thakuria2024}
D.~Thakuria, A.~Srivastav, B.~Mohan, A.~Kumari, and A.~K. Pati,
Generalised quantum speed limit for arbitrary
time-continuous evolution,
J. Phys. A: Math. Theor. \textbf{57}, 025302 (2024).


\bibitem{Bures1969}
D.~J.~C. Bures,
An extension of Kakutani's theorem on infinite product
measures to the tensor product of semifinite $W^*$-algebras,
Trans. Am. Math. Soc. \textbf{135}, 199 (1969).

\bibitem{Uhlmann1976}
A.~Uhlmann,
The ``transition probability'' in the state space of a $*$-algebra,
Rep. Math. Phys. \textbf{9}, 273 (1976).

\bibitem{Jozsa1994}
R.~Jozsa,
Fidelity for mixed quantum states,
J. Mod. Opt. \textbf{41}, 2315 (1994).

\bibitem{NielsenChuang2000}
M.~A. Nielsen and I.~L. Chuang,
\emph{Quantum Computation and Quantum Information}
(Cambridge University Press, Cambridge, 2000).

\bibitem{Bengtsson2017}
I.~Bengtsson and K.~\.{Z}yczkowski,
\emph{Geometry of Quantum States: An Introduction to
Quantum Entanglement}, 2nd ed.
(Cambridge University Press, Cambridge, 2017).

\bibitem{WuYu2020}
S.-X. Wu and C.-S. Yu,
Quantum speed limit based on the bound of Bures angle,
Sci. Rep. \textbf{10}, 5500 (2020).

\bibitem{Osan2026}
T.~M. Os\'an, Y.~Alvarez, M.~Portesi, and P.~W. Lamberti,
Unified fidelity-based framework for quantum speed limits in open quantum systems,
Phys. Rev. A \textbf{113}, 022443 (2026).

\bibitem{Bhatia1997}
R.~Bhatia,
\emph{Matrix Analysis}
(Springer, Berlin, 1997).

\bibitem{Simon2005}
B.~Simon,
\emph{Trace Ideals and Their Applications}, 2nd ed.
(American Mathematical Society, Providence, RI, 2005).

\bibitem{Zhang2014}
Y.-J.~Zhang, W.~Han, Y.-J.~Xia, J.-P.~Cao, and H.~Fan,
Quantum speed limit for arbitrary initial states,
Sci. Rep. \textbf{4}, 4890 (2014).

\bibitem{Sun2015}
Z.~Sun, J.~Liu, J.~Ma, and X.~Wang,
Quantum speed limits in open systems: Non-Markovian dynamics without rotating-wave approximation,
Sci. Rep. \textbf{5}, 8444 (2015).

\bibitem{Ektesabi2017}
A.~Ektesabi, N.~Behzadi, and E.~Faizi,
Improved bound for quantum-speed-limit time in open quantum systems by introducing an alternative fidelity,
Phys. Rev. A \textbf{95}, 022115 (2017).

\bibitem{WuYu2018}
S.-X. Wu and C.-S. Yu,
Quantum speed limit for a mixed initial state,
Phys. Rev. A \textbf{98}, 042132 (2018).

\bibitem{Campaioli2019}
F.~Campaioli, F.~A. Pollock, and K.~Modi,
Tight, robust, and feasible quantum speed limits for open dynamics,
Quantum \textbf{3}, 168 (2019).

\bibitem{MaiLiuYu2025}
Z.-y. Mai, Z.~Liu, and C.-s. Yu,
Family of attainable geometric quantum speed limits,
Quantum \textbf{9}, 1774 (2025).

\bibitem{MaiYu2025}
Z.-y. Mai and C.-s. Yu,
Attainable quantum speed limit for $N$-dimensional quantum systems,
Phys. Rev. A \textbf{112}, 052205 (2025).

\bibitem{Srivastav2025}
A.~Srivastav, V.~Pandey, B.~Mohan, and A.~K. Pati,
Family of exact and inexact quantum speed limits for
completely positive and trace-preserving dynamics,
Phys. Rev. A \textbf{112}, 052204 (2025).

\bibitem{Miszczak2009}
J.~A. Miszczak, Z.~Pucha\l a, P.~Horodecki, A.~Uhlmann, and K.~\.{Z}yczkowski,
Sub- and super-fidelity as bounds for quantum fidelity,
Quantum Inf. Comput. \textbf{9}, 0103 (2009).

\bibitem{Mendo2008}
P.~E.~M.~F.~Mendon\c{c}a, R.~d.~J.~Napolitano,
M.~A.~Marchiolli, C.~J.~Foster, and Y.~C.~Liang,
Alternative fidelity measure between quantum states,
Phys. Rev. A \textbf{78}, 052330 (2008).

\bibitem{Breuer2009}
H.-P. Breuer, E.-M. Laine, and J. Piilo,
Measure for the degree of non-Markovian behavior of quantum processes in open systems,
Phys. Rev. Lett. \textbf{103}, 210401 (2009).

\bibitem{Laine2010}
E.-M. Laine, J. Piilo, and H.-P. Breuer,
Measure for the non-Markovianity of quantum processes,
Phys. Rev. A \textbf{81}, 062115 (2010).

\bibitem{Xu2010}
Z.-Y. Xu, W.-L. Yang, and M. Feng,
Proposed method for direct measurement of the non-Markovian character of the qubits coupled to bosonic reservoirs,
Phys. Rev. A \textbf{81}, 044105 (2010).

\bibitem{Hou2011}
S.-C. Hou, X.-X. Yi, S.-X. Yu, and C.-H. Oh,
Alternative non-Markovianity measure by divisibility of dynamical maps,
Phys. Rev. A \textbf{83}, 062115 (2011).

\bibitem{Watrous2018}
J.~Watrous,
\emph{The Theory of Quantum Information}
(Cambridge University Press, Cambridge, 2018).

\bibitem{vonNeumann1937}
J.~von Neumann,
Some matrix inequalities and metrization of matrix space,
Tomsk Univ. Rev. \textbf{1}, 286 (1937);
reprinted in \emph{John von Neumann Collected Works},
Vol.~IV, edited by A.~H. Taub
(Pergamon, Oxford, 1962), pp.~205--218.

\bibitem{Mirsky1975}
L.~Mirsky,
A trace inequality of John von Neumann,
Monatsh. Math. \textbf{79}, 303 (1975).

\bibitem{Grigorieff1991}
R.~D. Grigorieff,
A note on von Neumann's trace inequality,
Math. Nachr. \textbf{151}, 327 (1991).

\bibitem{Hubner1992}
M.~H\"ubner,
Explicit computation of the Bures distance for density matrices,
\textit{Phys. Lett. A} \textbf{163}, 239--242 (1992).

\bibitem{Breuer1999} H.-P. Breuer, B. Kappler, and F. Petruccione,
``Stochastic wave-function method for non-Markovian quantum master equations,''
Phys. Rev. A \textbf{59}, 1633 (1999).

\bibitem{Breuer2007} H.-P. Breuer and F. Petruccione,
\textit{The Theory of Open Quantum Systems}
(Oxford University Press, Oxford, 2007).

\end{thebibliography}
\end{document}